\documentclass[preprint,12pt]{elsarticle}
\usepackage{amsmath,amssymb,amsthm,bm,booktabs,graphicx,tikz,longtable,array}
\usepackage[margin=2.5cm]{geometry}
\usepackage[hidelinks]{hyperref}
\newcommand{\eps}{\bm\varepsilon}
\newcommand{\sig}{\bm\sigma}
\newcommand{\dd}{\,\mathrm d}
\newcommand{\chic}{\chi_{\mathrm c}}
\newcommand{\Filt}{\mathcal F}
\newcommand{\defeq}{\mathrel{\mathop:}=}
\newtheorem{prop}{Proposition}
\newtheorem{cor}{Corollary}
\newtheorem{lem}{Lemma}
\theoremstyle{remark}
\journal{}
\begin{document}
\begin{frontmatter}
\title{A unified theory of variational damage models: parameter space, duality, probabilistic representation and energy filtering}
\author[TU]{Huilong Ren\corref{cor1}}
\ead{huilong.ren@tongji.edu.cn}
\author[TU,LUH]{Xiaoying Zhuang}
\author[BUW]{Timon Rabczuk}
\cortext[cor1]{Corresponding author.}
\address[TU]{State Key Laboratory of Disaster Reduction in Civil Engineering, College of Civil Engineering, Tongji University, Shanghai 200092, China}
\address[LUH]{Institute of Photonics, Faculty of Mathematics and Physics, Leibniz University Hannover, 30167 Hannover, Germany}
\address[BUW]{Institute of Structural Mechanics, Bauhaus-Universit\"at Weimar, 99423 Weimar, Germany}
\begin{abstract}
In the variational damage model (VDM) the energy functional contains the damage variable but not its gradient. The damage variable can therefore be eliminated at the material point, and the displacement remains the sole primary field. This paper establishes a unified theory of such models. Degradation and crack functions constructed from incomplete Beta functions yield a four-parameter family with an elementary damage evolution law. Two exponents determine whether damage evolves continuously, evolves with a jump, or leads to brittle failure, and every member with continuous damage evolution exhibits a single stress peak. The class of all VDMs is then characterised: the effective energy densities are in one-to-one correspondence with probability laws of unit mean. This correspondence implies a duality between stored energy and damage resistance, sharp bounds on the damage threshold and the tensile strength, and the identification of a model from a measured softening curve. The local model is ill posed owing to strain softening. A self-adjoint filter that acts on the energy density inside the functional provides the regularisation and preserves the variational structure and all results at the material point. Minimisers exist in each time step, finite element minimisers converge, and a single calibration of the length parameters holds for all models and leads to the Griffith energy in the limit of vanishing filter radius. Straight, curved and twisting cracks are compared with phase-field computations, sharp-crack analyses and experiments. In beams with three holes the observed crack paths, including the passage of the crack between two holes, are reproduced with mean deviations below 2~mm.
\end{abstract}
\end{frontmatter}

\section{Introduction}
Continuum damage mechanics describes the progressive stiffness degradation of a solid by internal variables that represent the density of microdefects \cite{Kachanov1958,Krajcinovic1982}. The variational approach to fracture, in contrast, regards crack propagation as the result of a competition between the elastic energy stored in the bulk and the energy dissipated by the creation of new crack surfaces \cite{Francfort1998,Bourdin2008}. Phase-field models \cite{Bourdin2000,Miehe2010b,Amor2009} and gradient damage models \cite{Pham2011} combine the two approaches: a scalar field $d$ degrades the elastic energy density, and its gradient enters the functional together with an internal length. The gradient controls the width of the localisation band, but damage is then governed by a partial differential equation that is coupled to the equilibrium equations. The degradation and crack functions determine the elastic limit, the strength and the softening behaviour. Marigo et al.\ \cite{Marigo2016} derived conditions on these functions for hardening and softening, Wu \cite{Wu2017,Wu2026} adjusted them to cohesive laws, and Tann\'e et al.\ \cite{Tanne2018} showed that the resulting strength controls crack nucleation.

The variational damage model (VDM) proposed by the authors and co-workers \cite{Ren2024VDM,Ren2025VDM} dispenses with the gradient term. The functional contains a degradation function $g(s)$ and a crack function $f(s)$, but no gradient of the damage variable $s$. Stationarity with respect to $s$ therefore yields an algebraic equation at each material point, and elimination of $s$ leads to an effective energy density that depends solely on the strain. The result is a hyperelastic law with a bounded energy, a type of law that Volokh \cite{Volokh2007} postulated directly in order to describe failure. The VDM has been implemented in a commercial finite element code \cite{Duan2025}, combined with peridynamics for dynamic fracture \cite{Ren2025PD}, and extended to quasi-brittle materials \cite{Duan2026a} and fibre-reinforced composites \cite{Duan2026b}. In a complementary line of work, softening laws were generated from cumulative distribution functions of the elastic energy density \cite{Ren2025CM}. In all these approaches each choice of the constitutive functions defines a separate model, and the models differ in fundamental respects, such as the existence of an elastic limit and the availability of a closed-form solution of the damage equation. A theory that characterises the entire class of admissible models and the relations between its members is still lacking.

A second issue concerns the consequences of strain softening. In local damage models the governing equations lose ellipticity in the post-peak regime; the strain localises in a band whose width is determined by the discretisation, and the dissipated energy is mesh dependent \cite{BazantOh1983,Pijaudier1987}. Nonlocal integral averaging \cite{Pijaudier1987,BazantJirasek2002} and gradient enhancement \cite{Peerlings1996} are established remedies. If a constitutive quantity is averaged after the governing equations have been derived, the variational structure is in general lost, whereas nonlocality introduced at the level of the energy preserves it \cite{Lorentz2003}. Energies in which a bounded function acts on a local average of the elastic energy density were introduced by Braides and Dal Maso \cite{BraidesDalMaso1997} to approximate the Mumford--Shah functional. They have been extended to linear elasticity \cite{LussardiNegri2007,Scilla2021,Marziani2023} and shown to converge to energies of Griffith type as the averaging radius tends to zero. Separate degradation and crack functions and an irreversible damage variable are not considered in these works.

Both issues are addressed here within a single variational framework. A four-parameter family of degradation and crack functions with an elementary damage equation is introduced and completely classified. The effective energies of all VDMs are then shown to be the concave, positively homogeneous functions of stored energy and damage resistance or, equivalently, to be in one-to-one correspondence with probability laws of unit mean. In \cite{Ren2025CM} the distribution is the constitutive input; here it is derived from the pair $(g,f)$, and the correspondence yields a duality, bounds on the tensile strength and the identification of a model from a softening curve. The results also apply to the functions proposed in \cite{Duan2026a} if these satisfy the hypotheses of Section~\ref{sec:framework}. Finally, a filter of the energy densities inside the functional is shown to preserve the pointwise elimination of damage, to restore the existence of minimisers and the convergence of finite element minimisers, and to lead to the Griffith energy in the limit of vanishing radius.

The paper is organised as follows. Section~\ref{sec:framework} reviews the VDM and establishes the elimination of the damage variable for general constitutive functions. The four-parameter family is defined and classified in Section~\ref{sec:family}, and the set of all models is characterised in Section~\ref{sec:all}. Section~\ref{sec:irr} addresses irreversibility and rate dependence, Section~\ref{sec:ill} the ill-posedness of the local model, and Section~\ref{sec:filter} the filtered functional. Numerical examples in two and three dimensions are presented in Section~\ref{sec:num}. A discussion and the conclusions follow in Sections~\ref{sec:disc} and~\ref{sec:conc}. Further admissible functions and the longer proofs are given in the appendices.

\section{The variational framework}\label{sec:framework}
\subsection{Kinematics and energies}
Consider a deformable body that occupies the domain $\Omega$ with boundary $\partial\Omega=\partial\Omega_u\cup\partial\Omega_t$, $\partial\Omega_u\cap\partial\Omega_t=\varnothing$. The displacement $\bm u$ is prescribed on $\partial\Omega_u$, $\bm u=\bm u_D$, and the traction $\bm t_N$ is prescribed on $\partial\Omega_t$. Small strains are assumed, $\eps=\tfrac12(\nabla\bm u+\nabla^{\mathsf T}\bm u)$, loading is quasi-static, and the body force $\bm b$ and the traction $\bm t_N$ are dead loads.

To account for the unilateral character of damage in tension and compression, the elastic energy density of the initial phase is decomposed spectrally \cite{Miehe2010a},
\begin{equation}\label{eq:split}
\phi^\pm(\eps)=\tfrac{\lambda}{2}\langle\operatorname{tr}\eps\rangle_\pm^2+\mu\sum_i\langle\varepsilon_i\rangle_\pm^2,\qquad
\sig^\pm=\frac{\partial\phi^\pm}{\partial\eps}=\lambda\langle\operatorname{tr}\eps\rangle_\pm\bm I+2\mu\sum_i\langle\varepsilon_i\rangle_\pm\,\bm n_i\otimes\bm n_i,
\end{equation}
where $\langle x\rangle_\pm=(x\pm|x|)/2$, $\lambda$ and $\mu$ are the Lam\'e constants, and $\varepsilon_i$, $\bm n_i$ are the principal strains and directions. Degradation is confined to the tensile part $\phi^+$. Alternative decompositions, for instance the volumetric--deviatoric split \cite{Amor2009}, can be adopted without modification of the subsequent developments.

\subsection{Review of the basic model}\label{sec:basic}
In its basic form \cite{Ren2024VDM,Ren2025VDM} the VDM is given by the functional
\begin{equation}\label{eq:basic}
\Phi[\bm u,s]=\int_\Omega\Big[(1-s)^2\phi^+(\eps)+\phi^-(\eps)+s^2\,\frac G\ell-\bm b\cdot\bm u\Big]\dd V-\int_{\partial\Omega_t}\bm t_N\cdot\bm u\dd A,
\end{equation}
where $s\in[0,1]$ is the damage variable, $G$ the critical energy release rate and $\ell$ a length parameter. It differs from the phase-field functional by the absence of the gradient term. Its first variation,
\begin{equation}
\delta\Phi=\int_\Omega\Big\{\big[(1-s)^2\sig^++\sig^-\big]:\delta\eps-\bm b\cdot\delta\bm u+2\Big[s\,\frac G\ell-(1-s)\,\phi^+\Big]\delta s\Big\}\dd V-\int_{\partial\Omega_t}\bm t_N\cdot\delta\bm u\dd A,
\end{equation}
yields equilibrium with the stress $\sig=(1-s)^2\sig^++\sig^-$ and an algebraic equation for the damage variable, with the solution
\begin{equation}\label{eq:basic-s}
s=\frac{\phi^+}{\phi^++G/\ell} .
\end{equation}
Substitution of \eqref{eq:basic-s} into \eqref{eq:basic} eliminates $s$ and leaves a nonlinear functional of the displacement alone,
\begin{equation}\label{eq:basic-red}
\widehat\Phi[\bm u]=\int_\Omega\Big[\frac{\phi^+(\eps)}{1+\phi^+(\eps)\,\ell/G}+\phi^-(\eps)-\bm b\cdot\bm u\Big]\dd V-\int_{\partial\Omega_t}\bm t_N\cdot\bm u\dd A,
\end{equation}
whose Euler--Lagrange equation is
\begin{equation}\label{eq:basic-eq}
\nabla\cdot\sig+\bm b=\bm0,\qquad \sig=\frac{\sig^+}{\big(1+\phi^+\ell/G\big)^2}+\sig^- .
\end{equation}
The stress obtained from the reduced functional coincides with that obtained from \eqref{eq:basic}, since the energy is stationary with respect to $s$. The VDM is thus equivalent to a hyperelastic law with softening, and it can be implemented as a material routine.

\begin{figure}[t]\centering
\includegraphics[width=\textwidth]{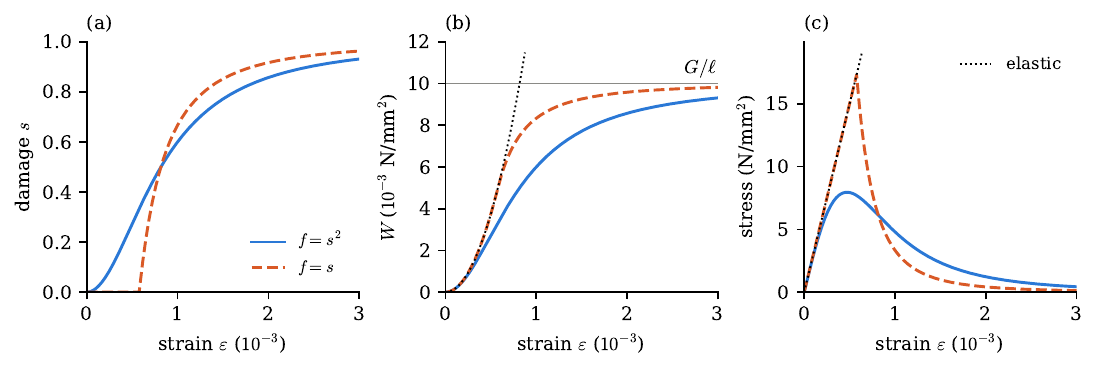}
\caption{Basic model in uniaxial tension for the crack functions $f=s^2$ and $f=s$: (a) damage, (b) effective energy density, (c) stress. $E=30$~GPa, $G=0.1$~N/mm, $\ell=10$~mm.}\label{fig:bar}
\end{figure}

If the crack function $s^2$ is replaced by $s$, the same procedure gives a model with an elastic limit,
\begin{equation}\label{eq:basic-II}
s=\Big\langle1-\frac{G}{2\ell\phi^+}\Big\rangle_+,\qquad
\sig=\min\Big\{1,\Big(\frac{G}{2\ell\phi^+}\Big)^2\Big\}\,\sig^++\sig^- .
\end{equation}
Figure~\ref{fig:bar} compares the two models in uniaxial tension, $\phi^+=\tfrac12E\varepsilon^2$, for $E=30$~GPa, $G=0.1$~N/mm and $\ell=10$~mm. The first model reaches its peak stress $\tfrac{3\sqrt3}{16}\sqrt{2EG/\ell}=7.95$~MPa at $s=\tfrac14$, the second its peak stress $\sqrt{EG/\ell}=17.3$~MPa at the elastic limit; both dissipate the energy $G/\ell$ per unit volume. The constitutive functions thus control the strength and the onset of damage at given $E$, $G$ and $\ell$, which motivates the general theory developed below.

\subsection{General functional}
With a degradation function $g$ and a crack function $f$, the functional of the VDM reads
\begin{equation}\label{eq:single}
\Phi[\bm u,s]=\int_\Omega\big[g(s)\,\phi^++\phi^-+f(s)\,\Lambda-\bm b\cdot\bm u\big]\dd V-\int_{\partial\Omega_t}\bm t_N\cdot\bm u\dd A .
\end{equation}
where $\Lambda=G/\ell$ is the energy per unit volume that must be supplied to damage the material point completely. It opposes the driving energy density $\phi^+$ and is referred to as the \emph{damage resistance}.

The functions $g$ and $f$ satisfy the following hypotheses.
\begin{itemize}
\item[(H1)] $g,f$ are continuous on $[0,1]$ and continuously differentiable on $(0,1)$, with $g(0)=1$, $g(1)=0$, $f(0)=0$, $f(1)=1$, $g'<0$ and $f'\ge0$.
\item[(H2)] The ratio
\begin{equation}\label{eq:rdef}
r(s)\defeq-\frac{f'(s)}{g'(s)}
\end{equation}
is strictly increasing on $(0,1)$.
\end{itemize}
Hypothesis (H1) is standard. Hypothesis (H2) is the essential constitutive restriction: as demonstrated below, it ensures that the damage variable is uniquely determined by the energies and depends continuously on them. In gradient damage models the monotonicity of the same ratio characterises strain-hardening materials and guarantees a unique homogeneous response \cite{Marigo2016}. Neither $g$ nor $f$ is required to be convex. Section~\ref{sec:env} shows that (H2) is also necessary for a continuous damage response.

\subsection{Governing equations}
Independent variations of $\bm u$ and $s$, with $\delta\bm u=\bm0$ on $\partial\Omega_u$, give
\begin{align}
\delta\Phi={}&\int_\Omega\sig:\delta\eps\dd V-\int_\Omega\bm b\cdot\delta\bm u\dd V-\int_{\partial\Omega_t}\bm t_N\cdot\delta\bm u\dd A
+\int_\Omega\big[g'(s)\phi^++f'(s)\Lambda\big]\delta s\dd V,\label{eq:var1}\\
\sig={}&g(s)\,\sig^++\sig^-.\label{eq:stress1}
\end{align}
Integration by parts and the arbitrariness of the variations yield
\begin{equation}\label{eq:strong1}
\nabla\cdot\sig+\bm b=\bm0\ \text{ in }\Omega,\qquad \sig\bm n=\bm t_N\ \text{ on }\partial\Omega_t,\qquad r(s)=\frac{\phi^+}{\Lambda}\ \text{ where }0<s<1 .
\end{equation}
At the end points $s=0$ and $s=1$ only one-sided variations are admissible, and the last condition is replaced by the variational inequality
\begin{equation}\label{eq:VI}
\big[g'(s)\phi^++f'(s)\Lambda\big](\hat s-s)\ge0\qquad\text{for all }\hat s\in[0,1].
\end{equation}
If $g'$ or $f'$ is unbounded at an end point, as for some members of the family introduced below, the sign of the bracket is understood as that of its one-sided limit. The pointwise minimisation \eqref{eq:W}, which is used in the following, requires no derivatives at the end points.

In phase-field models $\nabla\delta s$ appears in addition in \eqref{eq:var1}. Here no integration by parts is required for the damage variable, no boundary condition for $s$ arises, and the damage criterion is algebraic. The localisation width is introduced by the filter of Section~\ref{sec:filter}.

\subsection{Elimination of the damage variable}
Consider the pointwise minimisation of the integrand for a stored energy $\psi\ge0$ and a damage resistance $\Lambda>0$,
\begin{equation}\label{eq:W}
W(\psi,\Lambda)\defeq\min_{0\le s\le1}\big[g(s)\,\psi+f(s)\,\Lambda\big],\qquad \chi\defeq\frac{\psi}{\Lambda}.
\end{equation}
\begin{prop}[Damage and effective energy]\label{prop:one}
Let \textup{(H1)} and \textup{(H2)} hold and set $\chic=r(0^+)$. The minimum in \eqref{eq:W} is attained at the unique point
\begin{equation}\label{eq:sstar}
s^*(\chi)=\begin{cases}0,&\chi\le\chic,\\ r^{-1}(\chi),&\chic<\chi<r(1^-),\\ 1,&\chi\ge r(1^-),\end{cases}
\end{equation}
which is a continuous and non-decreasing function of $\chi$. The effective energy $W$ is continuously differentiable, concave, positively homogeneous of degree one and bounded by $W\le\min(\psi,\Lambda)$. Moreover,
\begin{equation}\label{eq:env}
\frac{\partial W}{\partial\psi}=g(s^*),\qquad\frac{\partial W}{\partial\Lambda}=f(s^*).
\end{equation}
\end{prop}
\begin{proof}
Let $h(s)=g(s)\psi+f(s)\Lambda$. On $(0,1)$ we have $h'(s)=\Lambda\,(-g'(s))\,[r(s)-\chi]$, which has the sign of $r(s)-\chi$. Because $r$ is strictly increasing, $h$ first decreases and then increases, or is monotone, and its minimiser is given by \eqref{eq:sstar}. Continuity and monotonicity of $s^*$ follow from those of $r$. The values $h(0)=\psi$ and $h(1)=\Lambda$ give the upper bound.

Let $(\psi,\Lambda)$ and $(\psi',\Lambda')$ be two states with minimisers $s$ and $s'$. Using each minimiser as a trial value in the other problem gives
\begin{equation}
g(s')\Delta\psi+f(s')\Delta\Lambda\le W(\psi',\Lambda')-W(\psi,\Lambda)\le g(s)\Delta\psi+f(s)\Delta\Lambda ,
\end{equation}
with $\Delta\psi=\psi'-\psi$ and $\Delta\Lambda=\Lambda'-\Lambda$. As the second state approaches the first, $s'\to s$, and the two bounds differ by a term of higher order. Hence $W$ is differentiable with the derivatives \eqref{eq:env}, which are continuous. As an infimum of linear functions, $W$ is concave and homogeneous of degree one.
\end{proof}
The minimum over a pointwise variable that leaves a concave, bounded function is also known from robust statistics, where it converts the rejection of outliers into a weighted least-squares problem \cite{BlackRangarajan1996}; damaged points correspond to outliers. Three consequences of the proposition are used throughout the paper. First, damage initiates when
\begin{equation}\label{eq:thr}
\psi>\chic\,\Lambda,\qquad \chic=\lim_{s\to0^+}\frac{f'(s)}{-g'(s)} .
\end{equation}
Secondly, the stress obtained by differentiating the reduced energy coincides with \eqref{eq:stress1}: the dependence of $s^*$ on the strain makes no contribution, either within the damaged regime or at the threshold, where $s^*$ itself is not differentiable. Thirdly, stationarity alone is insufficient, and the minimiser must be selected among the stationary points. If $g'(0)=f'(0)=0$, the value $s=0$ is stationary for every load, but it is a local maximum of $h$ as soon as $\chi>\chic$.

\subsection{Role of hypothesis \textup{(H2)}}\label{sec:env}
The mechanical meaning of hypothesis (H2) becomes apparent if damage is measured by the relative stiffness degradation $D=1-g(s)$. Because $g$ is strictly decreasing, the pair $(g,f)$ is equivalent to the single function
\begin{equation}\label{eq:efun}
e(D)\defeq f\big(g^{-1}(1-D)\big),\qquad e(0)=0,\quad e(1)=1,\qquad e'(D)=r(s),
\end{equation}
which represents the dissipated fraction of the fracture energy as a function of the relative stiffness degradation $D$, and
\begin{equation}\label{eq:We}
W(\psi,\Lambda)=\min_{0\le D\le1}\big[(1-D)\psi+e(D)\Lambda\big].
\end{equation}
Since $e'=r$, hypothesis (H2) states that $e$ is strictly convex.
\begin{prop}[Convexification]\label{prop:env}
Let $g,f$ be continuous on $[0,1]$ with the end values of \textup{(H1)}, $g$ strictly decreasing, and $0<f\le1$ on $(0,1]$. Then $W$ is unchanged if $e$ is replaced by its convex envelope $e^{**}$. The minimiser of \eqref{eq:We} is unique for every $\chi>0$, and it depends continuously on $\chi$, if and only if $e$ is strictly convex.
\end{prop}
\begin{proof}
Subtracting the linear function $D\psi/\Lambda$ from $e$ commutes with taking the convex envelope, and a continuous function on $[0,1]$ has the same minimum as its envelope. This proves the first statement. If $e$ is strictly convex, the objective in \eqref{eq:We} is strictly convex, so that the minimiser is unique, and it is continuous by compactness. Conversely, if $e$ is not strictly convex, then $e^{**}$ is affine on some interval $[D_1,D_2]$, $D_1<D_2$, which can be chosen maximal; it has a positive slope $\chi_0$ because $e^{**}(0)=0$ and $e>0$ on $(0,1]$. At the end points of a maximal interval $e=e^{**}$. For $\chi=\chi_0$ both $D_1$ and $D_2$ are minimisers.
\end{proof}
A model that violates (H2) remains well defined but is redundant. Its energy coincides with that of the convex function $e^{**}$, and the damage variable jumps from $D_1$ to $D_2$ at the load $\chi_0$; the intermediate states are energetically unfavourable and are not attained. For example, with $f=s$ a convex function $g$ yields an increasing $r$ and gradual stiffness degradation beyond a threshold, whereas for a concave $g$ the ratio $r$ decreases and failure is abrupt.

\section{A four-parameter family}\label{sec:family}
\subsection{Definition}
Let
\begin{equation}\label{eq:I}
I_s(a,b)=\frac{\Gamma(a+b)}{\Gamma(a)\Gamma(b)}\int_0^s\tau^{a-1}(1-\tau)^{b-1}\dd\tau,\qquad a,b>0,
\end{equation}
denote the regularised incomplete Beta function, which increases from $0$ to $1$ on $[0,1]$. We take
\begin{equation}\label{eq:beta}
g(s)=1-I_s(k,n),\qquad f(s)=I_s(p,q),\qquad \theta\defeq(k,n;p,q),\quad k,n,p,q>0 .
\end{equation}
Hypothesis (H1) is satisfied for all parameters; it admits the case in which $g'$ and $f'$ become unbounded at the end points. The derivatives are products of powers,
\begin{equation}
g'(s)=-\frac{\Gamma(k+n)}{\Gamma(k)\Gamma(n)}\,s^{k-1}(1-s)^{n-1},\qquad f'(s)=\frac{\Gamma(p+q)}{\Gamma(p)\Gamma(q)}\,s^{p-1}(1-s)^{q-1},
\end{equation}
and the ratio that governs damage evolution is therefore elementary, although $g$ and $f$ in general are not:
\begin{equation}\label{eq:r}
r(s)=R\,\frac{s^{\kappa}}{(1-s)^{\delta}},\qquad \kappa\defeq p-k,\quad \delta\defeq n-q,\quad R\defeq\frac{\Gamma(p+q)\,\Gamma(k)\,\Gamma(n)}{\Gamma(k+n)\,\Gamma(p)\,\Gamma(q)} .
\end{equation}
For integer parameters $g$ and $f$ are polynomials; for example, $(1,m+1;m+1,1)$ gives $g=(1-s)^{m+1}$ and $f=s^{m+1}$.

\subsection{Admissible region and classification}
\begin{figure}[t]\centering
\begin{tikzpicture}[scale=1.25,>=stealth,font=\small]
\fill[blue!7] (0,0) rectangle (4.4,4.4);
\fill[orange!9] (-3.2,0) rectangle (0,4.4);
\fill[orange!9] (0,-2.2) rectangle (4.4,0);
\fill[black!9] (-3.2,-2.2) rectangle (0,0);
\draw[->] (-3.2,0)--(4.8,0) node[right]{$\kappa=p-k$};
\draw[->] (0,-2.2)--(0,4.8) node[above]{$\delta=n-q$};
\draw[line width=1.6pt,red!70!black] (0,0.12)--(0,4.4);
\draw[line width=1.6pt,blue!70!black] (0.12,0)--(4.4,0);
\draw[thick] (0.09,0.09)--(4.4,4.4);
\draw[dashed] (0.05,0.1)--(2.2,4.4);
\draw[dashed] (0.1,0.05)--(4.4,2.2);
\draw[fill=white,thick] (0,0) circle (2.6pt);
\node[align=center] at (-1.6,-1.1) {brittle:\\ $W=\min(\psi,\Lambda)$};
\node[align=center] at (-1.75,1.1) {snap at onset,\\ then continuous};
\node[align=center] at (2.2,-1.35) {continuous,\\ then snap to failure};
\node[red!70!black,left,align=right] at (-0.1,3.2) {$\kappa=0$:\\ threshold};
\node[blue!70!black,below] at (2.5,-0.08) {$\delta=0$: failure at finite load};
\node[right] at (4.45,4.4) {$\kappa/\delta=1$};
\node[above] at (2.2,4.4) {$\kappa/\delta=\tfrac12$};
\node[right] at (4.45,2.2) {$\kappa/\delta=2$};
\fill (1,1) circle (1.8pt) node[right=5pt,fill=blue!7,inner sep=1pt]{$(1,2;2,1)$};
\fill[red!70!black] (0,1.9) circle (1.8pt) node[left=3pt]{$(1,2;1,1)$};
\fill[blue!70!black] (1.5,0) circle (1.8pt) node[above=3.5pt,xshift=22pt,fill=blue!7,inner sep=1pt]{$(1,1;2,1)$};
\draw[<->,gray] (3.8,1.3) to[bend right=25] (1.3,3.8);
\node at (2.12,2.8) {duality};
\end{tikzpicture}
\caption{Classification of the four-parameter family in the plane of the exponents $(\kappa,\delta)$ (schematic positions). The admissible region $\mathcal P$ projects onto the closed first quadrant without the origin. Rays through the origin group models whose damage equation has the same algebraic form. The duality of Proposition~\ref{prop:dual} acts as a reflection about the diagonal.}\label{fig:P}
\end{figure}
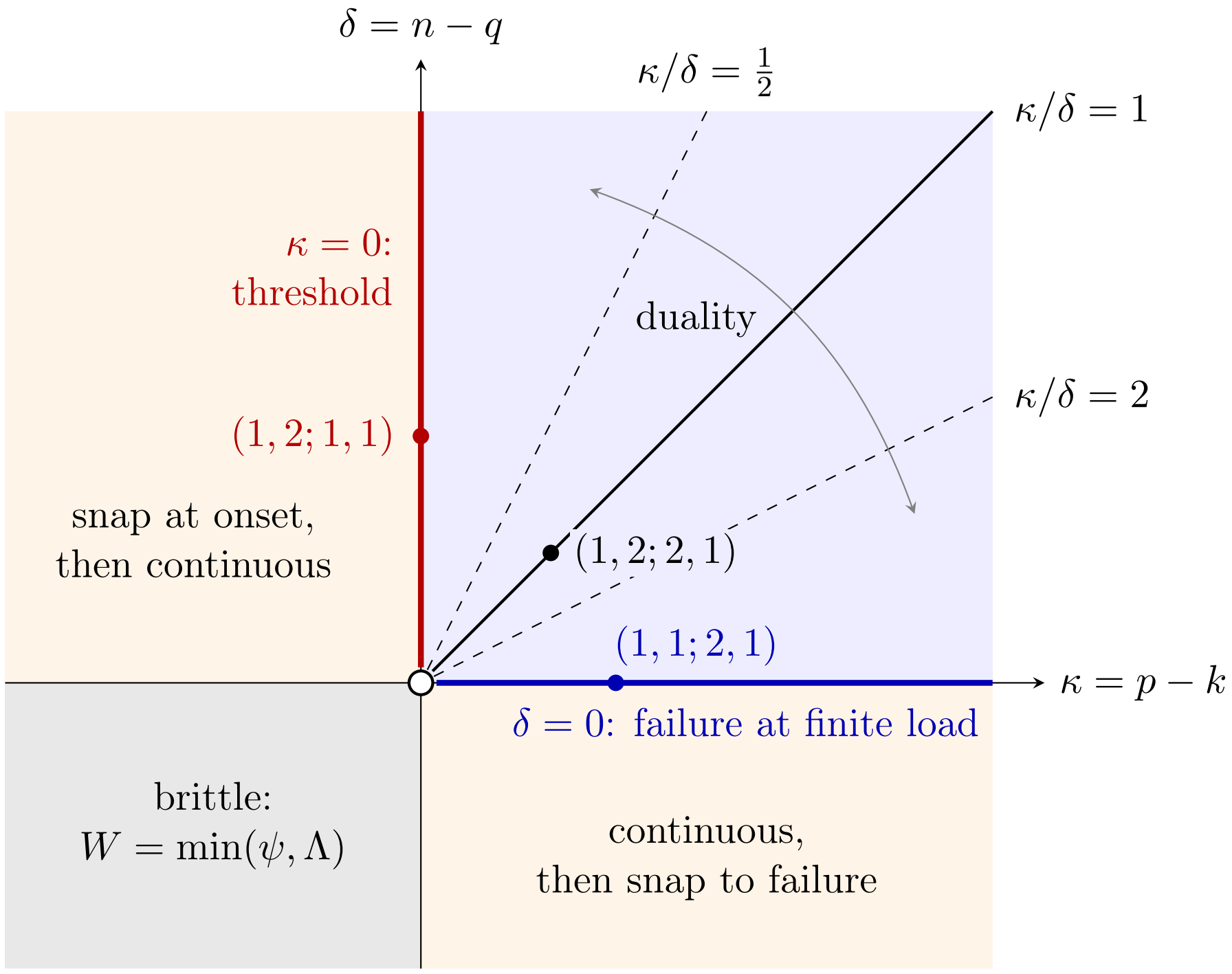

\begin{prop}[Admissible region]\label{prop:region}
For the family \eqref{eq:beta}, hypothesis \textup{(H2)} holds if and only if $\theta$ belongs to
\begin{equation}\label{eq:P}
\mathcal P=\{(k,n;p,q)\in\mathbb R_{>0}^4:\ \kappa\ge0,\ \delta\ge0,\ (\kappa,\delta)\ne(0,0)\}.
\end{equation}
\end{prop}
\begin{proof}
From \eqref{eq:r}, $r'/r=\kappa/s+\delta/(1-s)$. The sign of this expression is that of the affine function $\kappa(1-s)+\delta s$, which has the end values $\kappa$ and $\delta$. It is positive throughout the open interval $(0,1)$ if and only if both are non-negative and at least one is positive.
\end{proof}
The damage evolution law depends on $\theta$ solely through $\kappa$, $\delta$ and $R$, and the two exponents govern distinct stages of the damage process.
\begin{itemize}
\item \emph{Damage initiation.} If $\kappa=0$, the response is elastic up to the threshold $\chic=R$. If $\kappa>0$, there is no elastic range, and damage evolves from the beginning of loading according to $s^*\simeq(\chi/R)^{1/\kappa}$ for small $\chi$.
\item \emph{Final failure.} If $\delta=0$, complete damage is reached at the finite value $\chi=R$. If $\delta>0$, complete damage is approached asymptotically, $1-s^*\simeq(\chi/R)^{-1/\delta}$ for large $\chi$.
\end{itemize}
The response outside $\mathcal P$ follows from Proposition~\ref{prop:env}, which permits a classification of the entire parameter space.
\begin{prop}[Outside the admissible region]\label{prop:quad}
Let $k,n,p,q>0$ and $\theta\notin\mathcal P$.
\begin{enumerate}
\item[(i)] If $\kappa\le0$ and $\delta\le0$, then $W=\min(\psi,\Lambda)$, independently of $\theta$.
\item[(ii)] If $\kappa<0<\delta$, the equation $f(s)=r(s)\,[1-g(s)]$ has exactly one solution $s_J\in(0,1)$. The material is undamaged for $\chi<\chi_J\defeq r(s_J)$, where $\chi_J<1$; at $\chi_J$ damage jumps to $s_J$, and for $\chi>\chi_J$ it evolves continuously according to $r(s)=\chi$ on the increasing branch of $r$.
\item[(iii)] If $\delta<0<\kappa$, damage evolves continuously from the beginning of loading up to a load larger than one, at which it jumps to $s=1$.
\end{enumerate}
\end{prop}
The proof, which is given in \ref{app:proofs}, constructs the convex envelope of $e$: it is the diagonal in case (i), and a chord from the origin followed by $e$ itself in case (ii).
The four quadrants of the $(\kappa,\delta)$ plane thus correspond to four types of behaviour, see Fig.~\ref{fig:P}: continuous damage, snap at onset, snap at failure, and brittle fracture. The entire closed quadrant $\kappa,\delta\le0$ reduces to a single energy; the corner $\kappa=\delta=0$ is therefore termed the brittle limit.

\subsection{Closed-form solutions}
For $\delta>0$ define $\alpha=(\chi/R)^{1/\delta}$. The damage equation $r(s)=\chi$ becomes
\begin{equation}
\frac{s^{\kappa/\delta}}{1-s}=\alpha ,
\end{equation}
so that its algebraic type is determined by the ratio $\kappa/\delta$ alone. The cases that admit a compact closed-form solution are summarised in Table~\ref{tab:closed}. For other ratios the unique solution is computed by a scalar root-finding algorithm. The derivative of the damage variable with respect to the load is explicit for every member of the family,
\begin{equation}\label{eq:ds}
\frac{\dd s^*}{\dd\chi}=\frac{1}{r'(s)}=\frac1\chi\,\frac{s(1-s)}{\kappa(1-s)+\delta s} ,
\end{equation}
which renders the evaluation of the consistent tangent \eqref{eq:tan} computationally inexpensive.

\begin{table}[t]\centering
\caption{Members of the family with elementary damage solutions; $\alpha=(\chi/R)^{1/\delta}$.}\label{tab:closed}
\begin{tabular}{llll}
\toprule
$\kappa/\delta$ & Relation & $s^*(\chi)$ & Example $(g;f)$\\\midrule
$0$ & $k=p$ & $\max(0,1-1/\alpha)$ & $(1-s)^{m+1};\ s$\\
$\tfrac12$ & $k=p-\tfrac12(n-q)$ & $1-2/(1+\sqrt{1+4\alpha^2})$ & $(1-s)^{2m+1};\ s^{m+1}$\\
$1$ & $k=p-(n-q)$ & $\alpha/(1+\alpha)$ & $(1-s)^{m+1};\ s^{m+1}$\\
$2$ & $k=p-2(n-q)$ & $\tfrac12(\sqrt{\alpha^2+4\alpha}-\alpha)$ & $(1-s)^{m+1};\ s^{2m+1}$\\
$\infty$ & $n=q$ & $\min(1,(\chi/R)^{1/\kappa})$ & $1-s;\ s^{m+1}$\\
\bottomrule
\end{tabular}
\end{table}

Two members, which generalise the models of Section~\ref{sec:basic}, serve as reference models. \emph{Type I} is $(1,m+1;m+1,1)$, that is $g=(1-s)^{m+1}$ and $f=s^{m+1}$, for which
\begin{equation}\label{eq:type1}
s^*=\frac{\chi^{1/m}}{1+\chi^{1/m}},\qquad W=\frac{\psi}{(1+\chi^{1/m})^m} .
\end{equation}
\emph{Type II} is $(1,m+1;1,1)$, that is $g=(1-s)^{m+1}$ and $f=s$, with threshold $\chic=1/(m+1)$ and
\begin{equation}\label{eq:type2}
s^*=\max\big(0,1-[(m+1)\chi]^{-1/m}\big),\qquad W=\Lambda\Big(1-\frac{m}{m+1}[(m+1)\chi]^{-1/m}\Big)\quad\text{for }\chi>\chic .
\end{equation}

\subsection{Uniaxial response}\label{sec:uni}
Under proportional straining, $\eps=t\,\eps_0$ with $\phi^+=\tfrac12E_0t^2$ and constant $\Lambda$, the response is characterised by the conjugate stress $\sigma=\dd W/\dd t=g(s^*)E_0t$. The term uniaxial tension refers to the case $\psi=\tfrac12E\varepsilon^2$ with Young's modulus $E$ and the axial strain $\varepsilon$. It applies to a bar and, in the absence of an energy split, to a state of uniaxial stress, since the lateral strain then remains proportional to $\varepsilon$ during damage. With a spectral split the lateral contraction belongs to $\phi^-$, and uniaxial stress is no longer a case of proportional straining. Softening laws derived from arbitrary functions $g$ and $f$ may exhibit multiple stress peaks. Within the four-parameter family these are ruled out.
\begin{prop}[Single peak]\label{prop:peak}
Let $\theta\in\mathcal P$ and $\Lambda$ be constant. During damage growth the tangent modulus is
\begin{equation}\label{eq:D}
E_t=E\,\big[g(s)-D_s(s)\big],\qquad D_s(s)\defeq\frac{-2g'(s)\,s(1-s)}{\kappa(1-s)+\delta s}\ge0,
\end{equation}
and $\sigma$ has exactly one maximum, after which it decreases strictly to zero. If $\kappa=0$ and $k\le1$, the maximum is attained at the damage threshold. In all other cases damage initiates before the peak, and the peak state is the unique root of $g(s)=D_s(s)$ in $(0,1)$. The area under the stress--strain curve is $\Lambda$.
\end{prop}
The proof is given in \ref{app:proofs}.
The proposition provides a criterion for the selection of a model. Among the threshold models $\kappa=0$, those with $k\le1$ respond linearly elastically up to the peak, whereas those with $k>1$ exhibit hardening between the threshold and the peak. The parameter $k$ thus governs the pre-peak hardening. Type II ($k=1$) marks the transition between the two responses, with coincident peak and threshold; the model $(2,3;2,1)$, that is $g=(1-s)^3(1+3s)$ and $f=s^2$, has the threshold $\chic=\tfrac16$ and its peak at $\chi\approx0.211$. The normalised peak stress of representative members is reported in Table~\ref{tab:sig}.

\begin{table}[t]\centering
\caption{Threshold, state at the peak and strength factor $\varsigma=\sigma_{\max}/\sqrt{2E\Lambda}$ of some members of the family.}\label{tab:sig}
\begin{tabular}{lccccc}
\toprule
$(k,n;p,q)$ & $\kappa,\ \delta$ & $\chic$ & $\chi$ at peak & $s$ at peak & $\varsigma$\\\midrule
$(1,2;1,1)$ (Type II, $m=1$) & $0,\ 1$ & $1/2$ & $1/2$ & $0$ & $0.7071$\\
$(1,2;2,1)$ (Type I, $m=1$) & $1,\ 1$ & $0$ & $1/3$ & $1/4$ & $0.3248$\\
$(1,3;3,1)$ (Type I, $m=2$) & $2,\ 2$ & $0$ & $1/4$ & $1/3$ & $0.1481$\\
$(2,3;2,1)$ & $0,\ 2$ & $1/6$ & $0.211$ & $0.111$ & $0.4301$\\
$(1,1;2,1)$ & $1,\ 0$ & $0$ & $2/3$ & $1/3$ & $0.5443$\\
\bottomrule
\end{tabular}
\end{table}

\section{Structure of the set of all models}\label{sec:all}
\subsection{Characterisation}\label{sec:law}
Attention is now directed beyond the four-parameter family to the class of all VDMs, that is, all pairs $(g,f)$ admitted in Proposition~\ref{prop:env}. Different pairs may generate the same energy, because a monotone change of the damage variable leaves \eqref{eq:We} unchanged. The effective energy $W$, rather than the pair $(g,f)$, is therefore the natural object of study.
\begin{prop}[Characterisation]\label{prop:law}
For a function $W:(0,\infty)^2\to\mathbb R$ the following statements are equivalent.
\begin{enumerate}
\item[(a)] $W$ is the effective energy of a VDM.
\item[(b)] $W(\psi,\Lambda)=\mathbb E[\min(\psi,\Lambda T)]$ with a random variable $T>0$ of unit mean, $\mathbb E[T]=1$.
\item[(c)] $W$ is concave and positively homogeneous of degree one, $W(\psi,1)\to1$ for $\psi\to\infty$, and $W(1,\Lambda)\to1$ for $\Lambda\to\infty$.
\end{enumerate}
The law of $T$ is uniquely determined by $W$. The energy is continuously differentiable if and only if the distribution of $T$ is continuous, and this is the case if and only if damage is a continuous function of the load. If \textup{(H1)} and \textup{(H2)} hold, $T=r(S)$, where $S\in(0,1)$ has the distribution function $1-g$, and
\begin{equation}\label{eq:law}
g(s^*(\chi))=\Pr(T>\chi),\qquad f(s^*(\chi))=\mathbb E\big[T\,\mathbf 1_{\{T\le\chi\}}\big].
\end{equation}
\end{prop}
The proof is given in \ref{app:proofs}. Specifically, $T$ is the slope of $e^{**}$ at a uniformly distributed point, and its survival function is the right derivative of $\chi\mapsto W(\chi,1)$. The dissipated fraction $e^{**}$, plotted over the lost fraction of stiffness $D$, is the Lorenz curve of $T$ \cite{Gastwirth1971}: the more unequal the strengths, the further it lies below the diagonal, and the more gradual is the damage.
The representation admits the following interpretation. A material point behaves as a large ensemble of elements subjected to the same energy density $\psi$. An element of strength $T$ ruptures when $\psi$ reaches $\Lambda T$. The function $g$ is the fraction of intact elements, and $f$ is the dissipated fraction of the fracture energy. This interpretation underlies fibre-bundle models \cite{Daniels1945} and the statistical theory of damage \cite{Krajcinovic1982}. It is used here as a mathematical equivalence, without any assertion about the microstructure. For constant $\Lambda$ the identity $W=\int_0^\psi\Pr(\Lambda T>\eta)\dd\eta$ recovers the construction of softening laws from cumulative distribution functions \cite{Ren2025CM}. The condition of unit mean expresses that the specific fracture energy is exactly $\Lambda$.

The VDMs are thus in bijection with the probability laws of unit mean. In the four-parameter family, $S$ follows a Beta distribution with parameters $(k,n)$ and $T=RS^\kappa(1-S)^{-\delta}$; the constant $R$ does not represent an additional material parameter but merely normalises the mean. Type II corresponds to a Pareto law, and the models $(1,n;1,q)$ depend solely on the ratio $n/q$. The condition of a finite mean is by no means trivial. A distribution whose mean is infinite, such as one with a tail $1-F\sim1/\chi$, encloses an infinite area under the stress--strain curve and cannot be generated by a pair $(g,f)$ with finite $\Lambda$. An admissible example outside the family is the exponential law, $\Pr(T>\chi)=e^{-\chi}$, which gives the energy $W=\Lambda(1-e^{-\psi/\Lambda})$ of Volokh \cite{Volokh2007} and is generated by $g=1-s$ and $f=s+(1-s)\ln(1-s)$.

As a by-product, the characterisation resolves the inverse problem of identifying a model from a measured softening curve.
\begin{cor}[Identification]\label{cor:inv}
Let $\sigma(\varepsilon)$ be a uniaxial tension curve in the sense of Section~\ref{sec:uni}, whose secant modulus $\sigma/\varepsilon$ is non-increasing, right-continuous, tends to $E$ for $\varepsilon\to0$ and to zero for $\varepsilon\to\infty$, and which encloses the finite area $\Lambda=\int_0^\infty\sigma\dd\varepsilon$. There is exactly one effective energy of a VDM that reproduces it, namely that of the law
\begin{equation}
\Pr(T>\chi)=\frac{\sigma(\varepsilon)}{E\varepsilon},\qquad\chi=\frac{E\varepsilon^2}{2\Lambda}.
\end{equation}
\end{cor}
\begin{proof}
The right-hand side is a survival function. Its integral is $\int_0^\infty\frac{\sigma}{E\varepsilon}\frac{E\varepsilon}{\Lambda}\dd\varepsilon=1$, so that the mean is one, and $\sigma=E\varepsilon\Pr(T>\chi)$ is the response of the model.
\end{proof}

\subsection{Duality}\label{sec:dual}
Statement (c) of Proposition~\ref{prop:law} is symmetric in $\psi$ and $\Lambda$, notwithstanding the distinct physical meanings of the two arguments. Their interchange therefore maps VDMs onto VDMs.
\begin{prop}[Duality]\label{prop:dual}
Let $W$ be the effective energy of a VDM generated by $(g,f)$ and $T$. Then $W^\star(\psi,\Lambda)\defeq W(\Lambda,\psi)$ is the effective energy of a VDM, and $(W^\star)^\star=W$. It is generated by
\begin{equation}\label{eq:dualgf}
g^\star(s)=f(1-s),\qquad f^\star(s)=g(1-s),\qquad r^\star(s)=\frac1{r(1-s)},
\end{equation}
if $f$ is strictly increasing, and by the law
\begin{equation}\label{eq:dualT}
\Pr(T^\star\in A)=\mathbb E\big[T\,\mathbf 1_{\{1/T\in A\}}\big].
\end{equation}
If $(g,f)$ satisfies \textup{(H1)} and \textup{(H2)}, so does $(g^\star,f^\star)$, and the damage variables are related by $s^*(\chi)+s^{*\star}(1/\chi)=1$. The four-parameter family is mapped onto itself,
\begin{equation}\label{eq:dual}
W_\theta^\star=W_{\theta^\star},\qquad\theta^\star=(q,p;n,k),\qquad(\kappa,\delta,R)\mapsto(\delta,\kappa,1/R),
\end{equation}
and $\mathcal P$ onto $\mathcal P$.
\end{prop}
\begin{proof}
The first statement follows from the symmetry of (c). Substituting $s=1-\hat s$ in \eqref{eq:W} gives $W(\Lambda,\psi)=\min_{\hat s}[g(1-\hat s)\Lambda+f(1-\hat s)\psi]$, which is \eqref{eq:dualgf} together with the relation between the damage variables. The function $r^\star$ is strictly increasing if $r$ is, and $f'=-g'r>0$ under (H1) and (H2). For the law, $\mathbb E[\min(\Lambda,\psi T)]=\mathbb E[T\min(\Lambda/T,\psi)]$ is the expectation of $\min(\psi,\Lambda T^\star)$ under the measure with density $T$, which is a probability measure because $\mathbb E[T]=1$. Finally, $I_{1-s}(a,b)=1-I_s(b,a)$ turns \eqref{eq:dualgf} into $g^\star=1-I_s(q,p)$ and $f^\star=I_s(n,k)$.
\end{proof}
By virtue of the duality, every statement on damage initiation has a counterpart for final failure. The threshold edge $\kappa=0$ is mapped onto the finite-failure edge $\delta=0$. At damage initiation the relative stiffness degradation scales as $1-g(s^*)\propto\chi^{k/\kappa}$ for $\chi\to0$ and $\kappa>0$, whereas near final failure the undissipated fraction of the fracture energy scales as $1-f(s^*)\propto\chi^{-q/\delta}$ for $\chi\to\infty$ and $\delta>0$; the two exponents are exchanged. In Table~\ref{tab:closed} the ratios $\tfrac12$ and $2$ form a dual pair, and so do $0$ and $\infty$. The duality pertains to the energy as a function of its two arguments and does not imply that a structure composed of the dual material exhibits a dual response, since $\psi$ depends on the strain whereas $\Lambda$ does not.

A model is self-dual if $W$ is a symmetric function. In the family this holds for $k=q$ and $n=p$, and then $R=1$. Type I is self-dual, and its effective energy can be written in the symmetric form
\begin{equation}\label{eq:sym}
W=\big(\psi^{-1/m}+\Lambda^{-1/m}\big)^{-m},
\end{equation}
which for $m=1$ is one half of the harmonic mean of the stored energy and the damage resistance.

\subsection{Ordering, bounds and the brittle limit}
\begin{prop}[Order and bounds]\label{prop:bounds}
Let $W$ be the effective energy of a VDM with law $T$.
\begin{enumerate}
\item[(i)] $W\le\min(\psi,\Lambda)$, and the largest deviation is
\begin{equation}\label{eq:dist}
\max_{\psi>0}\big[\min(\psi,\Lambda)-W(\psi,\Lambda)\big]=\tfrac12\Lambda\,\mathbb E|T-1|\le\tfrac12\Lambda\sqrt{\operatorname{Var}T},
\end{equation}
attained at $\psi=\Lambda$.
\item[(ii)] $W_1\le W_2$ for all arguments if and only if $T_1$ is larger than $T_2$ in the convex order, that is, $\mathbb E[c(T_1)]\ge\mathbb E[c(T_2)]$ for all convex functions $c$ for which the expectations exist. The brittle energy $\min(\psi,\Lambda)$, with $T\equiv1$, is the largest element.
\item[(iii)] Let $\chic$ and $r(1^-)$ denote the essential infimum and supremum of $T$, which agree with the earlier definitions under \textup{(H1)} and \textup{(H2)}. If $T$ has a continuous distribution, then $\chic<1<r(1^-)$: damage initiates before the stored energy density reaches $\Lambda$, and complete damage requires a stored energy density larger than $\Lambda$.
\item[(iv)] In uniaxial tension with $\psi=\tfrac12E\varepsilon^2$ and $\Lambda=G/\ell$, the peak stress is
\begin{equation}\label{eq:strength}
\sigma_{\max}=\varsigma\,\sqrt{\frac{2EG}{\ell}},\qquad\varsigma=\sup_{\chi>0}\sqrt\chi\,\Pr(T>\chi)\le1,
\end{equation}
and $\varsigma<1$ if $T$ has a continuous distribution. The bound cannot be improved.
\end{enumerate}
\end{prop}
The proof is given in \ref{app:proofs}; it relies solely on $\mathbb E[T]=1$ and the inequalities of Jensen and Markov.
Statement (iv) provides a direct calibration. Given $E$, $G$ and the tensile strength $\sigma_{\max}$, the length parameter is $\ell=2\varsigma^2EG/\sigma_{\max}^2$, and no VDM admits a value in excess of $2EG/\sigma_{\max}^2$. For Type II, $\varsigma=(m+1)^{-1/2}$; for Type I with $m=1$, $\varsigma=3\sqrt3/16\approx0.325$.

\begin{figure}[t]\centering
\includegraphics[width=\textwidth]{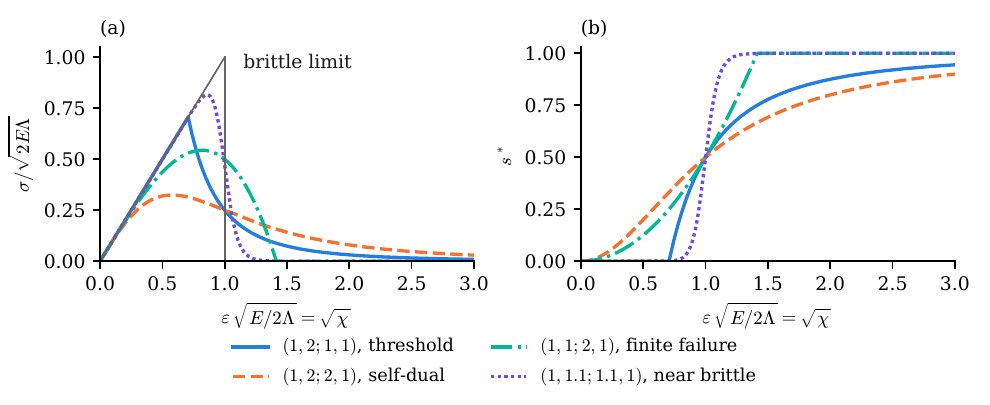}
\caption{Homogeneous uniaxial response of selected members of the family: (a) normalised stress and (b) damage versus normalised strain. The thin line in (a) is the brittle limit $W=\min(\psi,\Lambda)$.}\label{fig:homog}
\end{figure}

The law $T\equiv1$ gives $W=\min(\psi,\Lambda)$: the material point remains elastic until the stored energy density equals the damage resistance and then fails instantaneously. This is the local energy of brittle damage \cite{FrancfortGarroni2006}. By Proposition~\ref{prop:quad} it is attained in the family on the quadrant $\kappa,\delta\le0$. When $(\kappa,\delta)\to(0,0)$ within $\mathcal P$ at fixed $k$ and $q$, $S^\kappa(1-S)^{-\delta}\to1$ and $R\to1$, $\mathbb E|T-1|\to0$, and by \eqref{eq:dist} $W$ converges to the brittle energy uniformly in $\psi$. The admissible models are thus bounded from above by the brittle limit and approach it continuously; $\kappa$ quantifies the deviation from brittle behaviour at damage initiation, and $\delta$ that near final failure. Figure~\ref{fig:homog} illustrates the homogeneous response for one model on each edge, a self-dual model and a model close to the corner.

\section{Irreversibility and rate dependence}\label{sec:irr}
The damage \eqref{eq:sstar} depends on the current strain alone and would therefore decrease upon unloading. Irreversibility and rate effects are incorporated by constraining the admissible damage and by supplementing the functional with a dissipation potential. In a time step from $t^{(j)}$ to $t^{(j+1)}=t^{(j)}+\Delta t$ the incremental functional is
\begin{equation}\label{eq:inc}
\Phi^{(j+1)}=\Phi[\bm u,s]+\int_\Omega\frac{\eta G}{2\ell\Delta t}\big(s-s^{(j)}\big)^2\dd V,\qquad s\ge s^{(j)},
\end{equation}
with a viscosity $\eta\ge0$ that has the dimension of time. This structure is that of a generalised standard material; see \cite{MielkeRoubicek2006} for the mathematical theory of rate-independent damage.
\begin{prop}[Irreversible evolution]\label{prop:irr}
Let $\eta=0$, let $\Lambda=a$ be constant and let $\phi^+$ be continuously differentiable. The minimum of the integrand of \eqref{eq:inc} subject to $s^{(j)}\le s\le1$ is attained at
\begin{equation}\label{eq:irr}
s=\max\big\{s^{(j)},\,s^*(\phi^+/a)\big\},
\end{equation}
and the derivative of the reduced energy with respect to $\eps$ is the stress $\sig=g(s)\sig^++\sig^-$. If $\eps$ and $s$ are continuous and piecewise continuously differentiable in time, then with $A=\phi^-+g(s)\phi^+$ and $\mathcal D=a f(s)$
\begin{equation}\label{eq:diss}
\sig:\dot{\eps}=\dot A+\dot{\mathcal D},\qquad\dot{\mathcal D}=a\,f'(s)\,\dot s\ge0,\qquad0\le\mathcal D\le a .
\end{equation}
\end{prop}
\begin{proof}
The function $h$ in the proof of Proposition~\ref{prop:one} decreases up to $s^*$ and increases thereafter, so that its minimiser on $[s^{(j)},1]$ is \eqref{eq:irr}. This minimiser is unique and continuous in $\phi^+$, and the envelope argument of Proposition~\ref{prop:one} yields the stress. During the evolution either $\dot s=0$, or $s$ satisfies $g'(s)\phi^++f'(s)a=0$; hence $\dot s\,\partial(A+\mathcal D)/\partial s=0$, which gives the energy balance.
\end{proof}
Since $s^*$ is non-decreasing, the update has the closed form
\begin{equation}\label{eq:hist}
s(t)=s^*\Big(\frac1a\max_{\hat t\le t}\phi^+(\hat t)\Big),
\end{equation}
independently of the size of the time steps, as long as they contain the instants at which $\phi^+$ attains its running maximum. The customary history field \cite{Miehe2010b} is thus a consequence of the constrained minimisation.

For $\eta>0$ and $\Delta t\to0$ the minimisation of \eqref{eq:inc} yields
\begin{equation}\label{eq:visc}
\eta\,\dot s=\max\Big\{0,\,-\frac{\ell}{G}\big[g'(s)\phi^++f'(s)\Lambda\big]\Big\}
\end{equation}
as long as $s<1$. The positive part results from the constraint and need not be postulated. In the incremental problem the rate-independent law is recovered when $\eta/\Delta t\to0$. The two limits, however, do not commute in general. For the family, the right-hand side of \eqref{eq:visc} behaves as $s^{k-1}$ near $s=0$ when the load exceeds the threshold. For $k\ge2$ the state $s=0$ is an equilibrium of \eqref{eq:visc} that is not left in finite time, irrespective of the magnitude of the load and of $\eta$. The equilibrium is unstable, and the limit $\eta\to0$ gives the rate-independent law if the initial value of $s$ is positive. For $1<k<2$ the solution that starts from $s=0$ is not unique; the incremental minimisation selects one that leaves $s=0$. For $k\le1$ damage initiates immediately, and no such difficulty arises. Multiplication of \eqref{eq:visc} by $\dot s$ shows that the energy balance \eqref{eq:diss} acquires the additional dissipation $\eta G\dot s^2/\ell\ge0$. For $\eta>0$ the discrete problem for $s$ is a scalar equation, but its objective need not be unimodal for large $\Delta t$, because $g$ and $f$ are not assumed to be convex; the minimiser has to be selected. The numerical examples in this paper are rate independent.

\section{Ill-posedness of the local model}\label{sec:ill}
Elimination of the damage variable yields an effective energy with strain softening. This section examines the consequences for boundary value problems in the absence of regularisation.

\subsection{Absence of minimisers}
\begin{prop}[Bar in tension]\label{prop:bar}
Consider a bar $(0,L)$ with $\psi_1=\tfrac12E\langle u'\rangle_+^2$, $\phi^-=\tfrac12E\langle u'\rangle_-^2$, constant $\Lambda=a$, and the end displacements $u(0)=0$, $u(L)=U>0$. The infimum of the energy $\int_0^L[W(\psi_1,a)+\phi^-]\dd x$ over $u\in H^1(0,L)$ is zero for every $U$, and it is not attained.
\end{prop}
\begin{proof}
Let $u'=U/h$ on an interval of length $h$ and $u'=0$ elsewhere. The energy is at most $ah$ and tends to zero with $h$. An energy of zero would require $\psi_1=0$ and $\phi^-=0$ almost everywhere, because $W(\psi,a)=0$ only for $\psi=0$; then $u'=0$, which contradicts $U>0$.
\end{proof}
In a space that admits jumps the infimum would be attained by a displacement jump, which requires no energy. Along the minimising sequence the elongation localises in a zone of vanishing width $h$, and the energy dissipated per unit area, $ah=Gh/\ell$, vanishes with it. In a finite element computation $h$ is the element size.

\subsection{Loss of ellipticity}
In several space dimensions the local problem becomes ill posed once the incremental equilibrium equations cease to be elliptic \cite{RudnickiRice1975}. Rizzi et al.\ \cite{Rizzi1995} analysed this condition for scalar damage; for the VDM it takes a form in which the constitutive functions and the strain state are separated. For the sake of simplicity, attention is restricted to a model without energy split, $\phi=\tfrac12\eps:\mathbb C_0:\eps$ with positive definite $\mathbb C_0$, and constant $\Lambda$. Let $\bm\tau=\mathbb C_0:\eps$, and let $\bm A_0(\bm n)$ be the elastic acoustic tensor in the direction $\bm n$, $\bm b\cdot\bm A_0\bm b=(\bm b\otimes\bm n):\mathbb C_0:(\bm b\otimes\bm n)$.
By \eqref{eq:env} and \eqref{eq:ds}, the consistent tangent during damage growth is
\begin{equation}\label{eq:tan}
\mathbb C=g\,\mathbb C_0-\frac{-g'(s)}{\Lambda\,r'(s)}\,\bm\tau\otimes\bm\tau .
\end{equation}
\begin{prop}[Ellipticity]\label{prop:ell}
During damage growth the acoustic tensor of the tangent \eqref{eq:tan} is
\begin{equation}\label{eq:acoustic}
\bm A(\bm n)=g\,\bm A_0(\bm n)-\frac{D_s}{2\phi}\,(\bm\tau\bm n)\otimes(\bm\tau\bm n),
\end{equation}
with $D_s=2\chi(-g')/r'$, which is \eqref{eq:D} for the four-parameter family. It is positive definite for all $\bm n$ if and only if
\begin{equation}\label{eq:ell}
g>M(\eps)\,D_s,\qquad M(\eps)=\max_{|\bm n|=1}\frac{(\bm\tau\bm n)\cdot\bm A_0^{-1}(\bm n)(\bm\tau\bm n)}{2\phi(\eps)}\le1,
\end{equation}
and $M(\eps)=1$ if and only if $\eps=\tfrac12(\bm b\otimes\bm n+\bm n\otimes\bm b)$ for some $\bm b$ and $\bm n$.
\end{prop}
The proof is given in \ref{app:proofs}; the bound $M\le1$ is an application of the Cauchy--Schwarz inequality in the energy norm.
By Proposition~\ref{prop:peak}, $g=D_s$ is the peak of the stress under proportional straining. Proposition~\ref{prop:ell} therefore states that loss of ellipticity cannot precede this peak. It coincides with the peak if the strain is compatible with a jump of the displacement gradient across a plane, as in uniaxial strain and simple shear, and occurs later, or not at all, otherwise. Since $D_s/g\to2n/\delta$ for $s\to1$ in the four-parameter family, ellipticity is necessarily lost during damage evolution if $M(\eps)>\delta/(2n)$, and always if $\delta=0$. For the threshold models with $k\le1$, for which $D_s>g$ immediately after onset, the governing equations become ill posed at damage initiation in such states. Beyond this point plane perturbations of arbitrary wavelength are unstable, and no wavelength is preferred, since the tangent operator contains no internal length. The parameter $\ell$ does not remedy this deficiency. Together with $G$ it determines the tensile strength, see \eqref{eq:strength}, but it is not associated with a spatial derivative. Crack-band scaling \cite{BazantOh1983} restores the dissipated energy by equating $\ell$ to the element size, but the width and the orientation of the localisation band remain determined by the mesh.

\section{Filtered functional}\label{sec:filter}
\subsection{Filter}
Regularisation requires an internal length. It is introduced by a linear filter of radius $\ell_f>0$,
\begin{equation}\label{eq:filter}
(\Filt v)(\bm x)=\int_\Omega\overline w(\bm x,\bm y)\,v(\bm y)\dd V_{\bm y},
\end{equation}
whose kernel is bounded and measurable and satisfies
\begin{equation}\label{eq:kprop}
\overline w(\bm x,\bm y)=\overline w(\bm y,\bm x)\ge0,\qquad\int_\Omega\overline w(\bm x,\bm y)\dd V_{\bm y}=1,\qquad\overline w(\bm x,\bm y)=0\ \text{ for }|\bm x-\bm y|\ge\ell_f .
\end{equation}
Symmetry makes $\Filt$ self-adjoint with respect to the volume integral. The normalisation ensures $\Filt1=1$, so that homogeneous states remain unaltered, and by virtue of the non-negative kernel $\Filt$ is order preserving. The usual rescaling of a kernel $w(|\bm x-\bm y|)$ by its integral over $\Omega$ violates symmetry near the boundary. We use instead the symmetric scaling
\begin{equation}\label{eq:scale}
\overline w(\bm x,\bm y)=d(\bm x)\,w(|\bm x-\bm y|)\,d(\bm y),\qquad d(\bm x)\int_\Omega w(|\bm x-\bm y|)\,d(\bm y)\dd V_{\bm y}=1,
\end{equation}
with the kernel
\begin{equation}\label{eq:kernel}
w(\varrho)=\big(1-\varrho^2/\ell_f^2\big)^2\ \text{ for }\varrho<\ell_f,\qquad w(\varrho)=0\ \text{ otherwise}.
\end{equation}
Symmetric averaging that preserves constants has been used in nonlocal damage by Borino et al.\ \cite{Borino2003}. In the discrete setting the scaling always exists \cite{Sinkhorn1967}: with quadrature points $\bm x_a$ and weights $v_a>0$, the function $\tfrac12\sum_{a,b}v_av_bw_{ab}e^{z_a+z_b}-\sum_av_az_a$ is strictly convex and coercive in $\bm z$, because $w_{ab}\ge0$ and $w_{aa}>0$, and the stationarity condition of its unique minimiser is \eqref{eq:scale} with $d_a=e^{z_a}$. Borwein et al.\ \cite{Borwein1994} treat the corresponding problem for kernels; the bounds needed here, uniform in $\ell_f$, are given in the following lemma.
\begin{lem}[Symmetric scaling]\label{lem:scale}
Let $\Omega\subset\mathbb R^n$ be a bounded Lipschitz domain and let $w$ be the kernel \eqref{eq:kernel}, normalised to $\int_{\mathbb R^n}w\dd V=1$. For every $\ell_f>0$ there is exactly one positive continuous function $d$ on $\overline\Omega$ that satisfies \eqref{eq:scale}. For $\ell_f\le\ell_0$ there are constants $0<c\le1\le C$, independent of $\ell_f$, with $c\le d\le C$. For every $\eta>0$ there is a number $K$, independent of $\ell_f$, such that $|d(\bm x)-1|\le\eta$ at all points whose distance from $\partial\Omega$ is at least $K\ell_f$.
\end{lem}
The proof is given in \ref{app:proofs}. A different normalisation of $w$ changes $d$ by a constant factor and leaves $\overline w$ unchanged. The correction is thus confined to a boundary layer whose thickness is proportional to $\ell_f$.

\subsection{Filtered energy density}
The filter is applied to the energy density \emph{inside the functional}, $\overline\psi=\Filt\phi^+$. With $\Lambda=a=G/\ell$,
\begin{equation}\label{eq:fmulti}
\Phi_f=\int_\Omega\big[g(s)\,\Filt\phi^++\phi^-+f(s)\,a-\bm b\cdot\bm u\big]\dd V-\int_{\partial\Omega_t}\bm t_N\cdot\bm u\dd A .
\end{equation}
\begin{prop}[Filtered model]\label{prop:filter}
The stationarity conditions of \eqref{eq:fmulti} are the equilibrium equation and the traction condition in \eqref{eq:strong1} with the stress
\begin{equation}\label{eq:fstress}
\sig=\overline\pi\,\sig^++\sig^-,\qquad\overline\pi=\Filt[g(s)],
\end{equation}
and the pointwise damage condition $r(s)=\overline\psi/a$ where $0<s<1$, with the inequality corresponding to \eqref{eq:VI} at the end points.
\end{prop}
\begin{proof}
The damage variable appears in \eqref{eq:fmulti} without spatial operators, so that its variation is pointwise. For the displacement, self-adjointness gives
\begin{equation}
\int_\Omega g\,\Filt[\delta\phi^+]\dd V=\int_\Omega\Filt[g]\,\delta\phi^+\dd V=\int_\Omega\Filt[g]\,\sig^+:\delta\eps\dd V,
\end{equation}
and integration by parts completes the argument.
\end{proof}
The filter thus enters the field equations twice: the energy densities are averaged before the damage criterion is evaluated, and the resulting degradation factors are averaged before the stress is evaluated. The second average is by no means optional; it is a consequence of the first and of the variational principle. If it is omitted, as in formulations that merely substitute a nonlocal energy into the local stress--strain law, the resulting equations are in general not the Euler--Lagrange equations of a functional \cite{Lorentz2003}, and the tangent loses its symmetry. An alternative consists in filtering the damage variable, as is customary for the density in topology optimisation \cite{Bourdin2001,Lazarov2011}. Substituting $\Filt s$ in $g$ and $f$ also yields a variational model, but the condition for $s$ then involves the values of $s$ in a neighbourhood and gives rise to a global system of equations. Filtering of the energy densities, by contrast, preserves the defining feature of the VDM, namely the pointwise elimination of damage.

The results at the material point are statements about functions of the value $\psi\ge0$ and hold with $\overline\psi$ in place of $\psi$. Since $\Filt1=1$, the homogeneous response and the peak stress \eqref{eq:strength} are unchanged as long as the strain is uniform. The power balance \eqref{eq:diss} holds after integration over the body; the dissipation density $a f'(s)\dot s$ remains non-negative at every point.

\subsection{Existence and convergence}
The filter restores the existence of minimisers. In accordance with the numerical implementation, a small residual stiffness is added, and the damage variable is eliminated. The result is stated for a density that depends on $N$ filtered energies, which includes, for instance, separately filtered volumetric and deviatoric parts. Let
\begin{equation}\label{eq:J}
J(\bm u)=\int_\Omega\Big\{\overline W\big(\bm x,\Filt\psi_1,\dots,\Filt\psi_N\big)+\phi^-(\eps)+\epsilon\,\phi^+(\eps)\Big\}\dd V-L(\bm u),\qquad\epsilon>0 .
\end{equation}
The function $\overline W\ge0$ is assumed to be measurable in $\bm x$, non-decreasing in each of the filtered energies and Lipschitz continuous in them uniformly in $\bm x$, with $\overline W(\cdot,0,\dots,0)\in L^1(\Omega)$. For the single-phase model, $N=1$, $\psi_1=\phi^+$, and $\overline W(\bm x,\overline\psi)$ is the minimum of $g(s)\overline\psi+f(s)a$, supplemented by the viscous term if $\eta>0$, over $s^{(j)}(\bm x)\le s\le1$. As a minimum of functions that are affine in $\overline\psi$ with slopes $g(s)\in[0,1]$, it satisfies these assumptions.
\begin{prop}[Existence and convergence]\label{prop:exist}
Let $\Omega$ be a bounded Lipschitz domain, let $\lambda\ge0$, $\mu>0$, let $\partial\Omega_u$ have positive measure, let $L$ be a bounded linear functional on $H^1(\Omega)$, and let $\bm u_D$ be the trace of an $H^1$ function. Let the functions $\psi_i(\bm x,\eps)\ge0$ be measurable in $\bm x$ and convex in $\eps$, with $\psi_i(\bm x,\eps)\le c(|\eps|^2+\beta(\bm x))$, $\beta\in L^1(\Omega)$, and let the kernel satisfy \eqref{eq:kprop}.
\begin{enumerate}
\item[(i)] $J$ has a minimiser in the set of admissible displacements in $H^1(\Omega)$.
\item[(ii)] Let $V_h$ be a sequence of conforming finite element spaces whose admissible sets are dense in the limit $h\to0$, and let $\bm u_h$ minimise $J$ over $V_h$. Then $J(\bm u_h)\to\min J$, and every sequence $h\to0$ has a subsequence along which $\bm u_h$ converges strongly in $H^1(\Omega)$ to a minimiser of $J$. The filtered energies $\Filt\psi_i$ converge uniformly along this subsequence. For the single-phase model with \textup{(H1)}, \textup{(H2)} and $\eta=0$, the damage field also converges uniformly.
\end{enumerate}
\end{prop}
The proof is given in \ref{app:proofs}.
The key step, \eqref{eq:lsc}, is the pointwise inequality $\liminf\Filt\psi_i(\eps_m)\ge\Filt\psi_i(\eps)$ for weakly converging strains. For the VDM the function $\overline W$ is concave, not convex, and without the filter weak convergence of the energies provides no control of the values of $\overline W$. The filter converts weak convergence of the strains into a pointwise inequality, and the conclusion then follows from the monotonicity of $\overline W$, which reflects $g\ge0$. No convexity of $g$ or $f$ is used. The existence of minimisers and the convergence of displacements and energies do not require hypothesis (H2) either; it is needed for the convergence of the damage field, since $s^*$ has jumps without it.

The proposition concerns global minimisers of a single time step at fixed $\ell_f$, whereas iterative solvers generally deliver stationary points.

\subsection{Effect on localisation}
The mechanism is revealed by the linearised equations. Superimpose on an infinite homogeneous state, in which damage is growing everywhere, a perturbation $\bm b\,e^{\mathrm i\bm\xi\cdot\bm x}$ with $\bm\xi=|\bm\xi|\bm n$. In the interior $\Filt$ is a convolution, which multiplies the perturbation by the Fourier transform $\hat w(|\bm\xi|)$ of the normalised kernel. Linearising \eqref{eq:fstress} replaces \eqref{eq:acoustic} by
\begin{equation}\label{eq:disp}
\bm A(\bm\xi)=g\,\bm A_0(\bm n)-\hat w(|\bm\xi|)^2\,\frac{D_s}{2\phi}\,(\bm\tau\bm n)\otimes(\bm\tau\bm n).
\end{equation}
In the nonlocal damage model of Pijaudier-Cabot and Benallal \cite{PijaudierBenallal1993} the transform of the weight function enters in the same manner; here it is squared because the filter acts on the energy and, through its adjoint, on the stress. This matrix is positive definite if $\hat w^2M(\eps)D_s<g$. Long waves, $\hat w\approx1$, still lose stability at the same load as in the local model, which is a prerequisite for crack formation. Short waves are stable for every $g>0$, because $\hat w(|\bm\xi|)\to0$ for $|\bm\xi|\to\infty$. There is a shortest unstable wavelength, which is proportional to $\ell_f$. The localisation width is thus governed by the filter radius rather than by the element size, provided that the mesh resolves $\ell_f$.

\subsection{Crack energy and calibration}\label{sec:cal}
The filtered model contains two length parameters of distinct mechanical significance. The ratio $G/\ell$ sets the energy density at failure and hence the tensile strength; the radius $\ell_f$ sets the width of the damaged band. They are related through the dissipated energy of a fully developed, traction-free crack.
\begin{prop}[Energy of a crack]\label{prop:crack}
In the situation of Proposition~\ref{prop:bar} with $\epsilon=0$, let $L\ge2\ell_f$, and for every $\ell'<\ell_f$ let the kernel be bounded below by a positive constant on $\{|x-y|\le\ell'\}$. The infimum $J_{\inf}(U)$ of the filtered energy satisfies
\begin{equation}
J_{\inf}(U)\le\ell_f\,a\quad\text{for all }U,\qquad\lim_{U\to\infty}J_{\inf}(U)=\ell_f\,a>0 .
\end{equation}
The value $\ell_fa$ is the energy of a displacement jump at an end of the bar. A jump of arbitrary size at a distance of at least $\ell_f$ from both ends has the energy $2\ell_f\,a$.
\end{prop}
The proof is given in \ref{app:proofs}.
By Lemma~\ref{lem:scale} the kernel defined by \eqref{eq:scale} and \eqref{eq:kernel} satisfies the assumption. In contrast to the local model, fracture of the bar dissipates a finite energy. A crack at an end requires only half of this energy, because one half of the damaged strip lies outside the body. The calibration refers to a crack in the interior. For a fully developed crack of this kind the damage profile across the crack plane is
\begin{equation}\label{eq:profile}
s=1\ \text{ for }|y|<\ell_f,\qquad s=0\ \text{ for }|y|>\ell_f,
\end{equation}
which can also be seen from \eqref{eq:fstress}: a jump transmits no traction only if $\overline\pi=\Filt[g(s)]$ vanishes on the crack plane, which requires $s=1$ wherever the kernel is positive. The energy per unit crack area is $2\ell_fa=2\ell_fG/\ell$. It equals the prescribed toughness $G$ if
\begin{equation}\label{eq:cal}
\ell=2\ell_f .
\end{equation}
This relation relies solely on $f(1)=1$. It is the same for every member of the family and, more generally, for every VDM. In two and three dimensions the argument is formal, as it neglects the process zone, where $0<s<1$. A rigorous statement for vanishing $\ell_f$ is given in Section~\ref{sec:limit}, and the relation is tested numerically in Section~\ref{sec:num}.

\subsection{Limit of vanishing filter radius}\label{sec:limit}
The calibration \eqref{eq:cal} is corroborated by an established convergence theorem. Consider a model without energy split and with constant $G$. With $\ell=2\ell_f$ and $w(\chi)=W(\chi,1)$, homogeneity gives
\begin{equation}\label{eq:BDM}
\int_\Omega W\Big(\Filt\phi,\frac{G}{2\ell_f}\Big)\dd V=\frac1{\ell_f}\int_\Omega\omega\big(\ell_f\,\Filt\phi\big)\dd V,\qquad\omega(t)=\frac G2\,w\Big(\frac{2t}G\Big).
\end{equation}
This is the form studied in \cite{BraidesDalMaso1997,Scilla2021,Marziani2023}. The theorems there require that $\omega$ be non-decreasing with
\begin{equation}
\lim_{t\to0^+}\frac{\omega(t)}t=\alpha\in(0,\infty),\qquad\lim_{t\to\infty}\omega(t)=\beta\in(0,\infty),
\end{equation}
and by Proposition~\ref{prop:law}(c) every VDM satisfies these conditions with
\begin{equation}
\alpha=1,\qquad\beta=\frac G2 .
\end{equation}
\begin{cor}[Griffith limit]\label{cor:griffith}
Let $\phi=\tfrac12\eps:\mathbb C_0:\eps$ with positive definite $\mathbb C_0$, let $\ell=2\ell_f$, and let $\Filt$ be the filter with the symmetric scaling \eqref{eq:scale} of the kernel \eqref{eq:kernel}, or the convolution with the normalised kernel, for which $\phi$ is set to zero outside $\Omega$. For $\ell_f\to0$ the filtered energy of every VDM $\Gamma$-converges, with respect to convergence in measure, to
\begin{equation}\label{eq:griffith}
\int_\Omega\tfrac12\eps(\bm u):\mathbb C_0:\eps(\bm u)\dd V+G\,\mathcal H^{n-1}(J_{\bm u}),\qquad\bm u\in GSBD^2(\Omega),
\end{equation}
where $\Omega\subset\mathbb R^n$, $n\ge2$, is a bounded Lipschitz domain $GSBD^2(\Omega)$ is the space of generalised special functions of bounded deformation \cite{DalMaso2013}, and $J_{\bm u}$ is the jump set of the displacement.
\end{cor}
The proof, which rests on \cite[Theorem~2.1 and Corollary~2.3]{Marziani2023}, is given in \ref{app:proofs}.
The corollary explains the independence of the calibration from the model: only the slope of $w$ at the origin and its limit at infinity enter, and both are fixed by the characterisation of VDMs. All members of the family are therefore regularisations of the same Griffith energy; they differ in strength, onset and process zone at finite $\ell_f$. The same two quantities fix the elastic moduli and the toughness in the small-horizon limit of peridynamic models with concave bond potentials \cite{Lipton2016}. The result does not cover the energy split, irreversibility or prescribed boundary displacements, and it concerns the continuous functional. If $h/\ell_f$ is held fixed when $\ell_f\to0$, the surface energy retains a dependence on the mesh and on the direction of the crack \cite{LussardiNegri2007}; the mesh must be refined relative to the filter radius. A quantitative estimate of this effect is given in Section~\ref{ex:sec:bias}.

\subsection{Choice of the filter}
Two aspects merit attention in applications. First, $\ell_f$ is a material length and not a mesh parameter. With \eqref{eq:cal} the strength \eqref{eq:strength} becomes $\sigma_{\max}=\varsigma\sqrt{EG/\ell_f}$, so that strength and toughness determine $\ell_f=\varsigma^2EG/\sigma_{\max}^2$. Secondly, compact support of the kernel is essential. In an opening crack the local energy density increases without bound, and a kernel with an unbounded tail, such as that of a Helmholtz filter \cite{Lazarov2011}, would raise the filtered energy at any fixed distance above the threshold. The damaged band would then widen spuriously, as is known from gradient-enhanced models \cite{Geers1998}.

\section{Numerical examples}\label{sec:num}

\subsection{Discretisation and solution}\label{num:sec:discretisation}
Plane problems are discretised by four-node quadrilaterals with $2\times2$ Gauss integration. The filter becomes the sparse matrix
\begin{equation}\label{num:eq:discrete}
(\Filt\psi)_a=\sum_b A_{ab}\psi_b,\qquad A_{ab}=d_a\,w(|\bm x_a-\bm x_b|)\,d_b\,v_b,
\end{equation}
where $\bm x_a$ are the quadrature points, $v_a$ their weights, and the factors $d_a$ follow from the fixed-point iteration $d_a\leftarrow d_a\big[\sum_bA_{ab}\big]^{-1/2}$. By construction $v_aA_{ab}=v_bA_{ba}$, so that the discrete residual is the exact gradient of the discrete energy. In three dimensions eight-node hexahedra are employed; the energy density is first averaged over each element and then filtered between element centroids, and this operator is likewise self-adjoint, order preserving and exact for constants.

The damage variable is eliminated at the quadrature points, and the displacement is the sole global unknown. The equilibrium equations are solved by a Newton iteration with an energy-based line search. The consistent tangent consists of a local part, which has the sparsity of an ordinary stiffness matrix and is factorised \cite{Chen2008}, and a nonlocal part, which is applied as an operator within a preconditioned conjugate gradient iteration; an algebraic multigrid method replaces the factorisation in three dimensions. If the tangent is indefinite, the step for frozen damage is used, which is a step of alternate minimisation \cite{Bourdin2000} and always a descent direction. The residual stiffness is $\epsilon=10^{-9}$ in the plane computations. In all computations the final residual is below $10^{-6}$ relative to the reactions, and the damage variable did not decrease at any point in any step. The iteration delivers stationary points and does not establish that these are the global minimisers of Proposition~\ref{prop:exist}. Unless stated otherwise, the calibration \eqref{eq:cal}, $\ell=2\ell_f$, is adopted.

\subsection{Mesh dependence and calibration}\label{num:sec:mesh}
A unit square plate with an edge crack of length $a_0=0.3$ on its symmetry axis is loaded in mode~I by the vertical displacements $\pm v$ prescribed at its left edge, at a distance of at least $0.25$ from the crack plane. Crack propagation is stable under displacement control, so that the complete softening branch can be traced. By symmetry only the upper half is discretised. The data are $E=210$, $\nu=0.3$, $G=2.7\times10^{-3}$, $\ell_f=0.0125$ and $\ell=0.025$, with lengths measured in units of the plate width; the element sizes in the crack region are $h=\ell_f/2$, $\ell_f/4$ and $\ell_f/8$. Three members of the family are considered: Type~II with $m=1$, which possesses a threshold, Type~I with $m=1$, which does not, and $(2,3;2,1)$, which possesses a threshold but belongs to neither classical type. The reference is the Griffith solution of linear elastic fracture mechanics, obtained from the elastic compliance.

\begin{figure}[tbp]
\centering
\includegraphics[width=.66\textwidth]{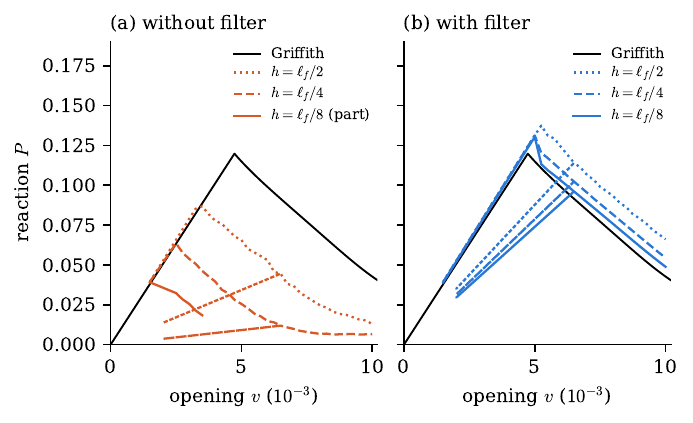}
\caption{Type~II model, $m=1$: reaction versus opening for successively refined meshes at fixed $\ell=0.025$. (a) Local model; (b) filtered model with $\ell_f=\ell/2$. The thin line is the Griffith solution obtained from the elastic compliance.}
\label{num:fig:load}
\end{figure}

The load--opening curves of the Type~II model are compared in Figure~\ref{num:fig:load}. Without the filter, a reduction of the element size by one half lowers the peak load from $0.0868$ to $0.0636$ and the energy dissipated per unit crack length from $0.51\,G$ to $0.25\,G$, in agreement with the value $2hG/\ell$ expected for a band of one element on either side of the crack plane. The results indicate convergence to zero fracture toughness. With the filter, in marked contrast, the curves converge towards one another and towards the Griffith solution. The load at the end of the test is $0.0662$, $0.0545$ and $0.0488$ on the three meshes; it follows a first-order law in $h$, whose extrapolation, $0.0432$, lies within about $1\,\%$ of the Griffith value $0.0427$.

\begin{table}[tbp]
\centering
\caption{Mesh study at fixed $\ell=0.025$. $P_{\max}$: peak reaction; $P_{\rm end}$, $E_s$: reaction and fracture energy at $v=0.01$; $\mathrm dE_s/\mathrm da$: slope over $0.4<a<0.7$; width: mean band width. The Griffith solution gives $P=0.1213$ at the onset of propagation and $P=0.0427$ at $v=0.01$.}
\label{num:tab:mesh}
\begin{tabular}{llcccccc}
\toprule
Model & Filter & $\ell_f/h$ & $P_{\max}$ & $P_{\rm end}$ & $E_s/G$ & $(\mathrm dE_s/\mathrm da)/G$ & width$/\ell$\\
\midrule
Type~II & no & 2 & 0.0868 & 0.0129 & 0.263 & 0.512 & 0.497\\
Type~II & no & 4 & 0.0636 & 0.0066 & 0.144 & 0.253 & 0.250\\
\addlinespace
Type~II & yes & 2 & 0.1374 & 0.0662 & 0.371 & 1.252 & 1.221\\
Type~II & yes & 4 & 0.1312 & 0.0545 & 0.370 & 1.127 & 1.099\\
Type~II & yes & 8 & 0.1303 & 0.0488 & 0.366 & 1.056 & 1.029\\
\addlinespace
Type~I & yes & 2 & 0.1225 & 0.0688 & 0.352 & 1.274 & 1.211\\
Type~I & yes & 4 & 0.1165 & 0.0574 & 0.353 & 1.139 & 1.090\\
Type~I & yes & 8 & 0.1151 & 0.0520 & 0.352 & 1.065 & 1.032\\
\addlinespace
$(2,3;2,1)$ & yes & 2 & 0.1183 & 0.0621 & 0.353 & 1.165 & 1.105\\
$(2,3;2,1)$ & yes & 4 & 0.1123 & 0.0519 & 0.352 & 1.048 & 1.002\\
$(2,3;2,1)$ & yes & 8 & 0.1106 & 0.0471 & 0.351 & 0.998 & 0.961\\
\bottomrule
\end{tabular}
\end{table}

Table~\ref{num:tab:mesh} summarises the results for the three members. On the finest mesh the dissipated energy per unit crack length deviates from the prescribed toughness by $+5.6\,\%$ for Type~II, $+6.5\,\%$ for Type~I and $-0.2\,\%$ for $(2,3;2,1)$. For Types~I and~II the trend is consistent with convergence to $G$. The differences between the members are confined to crack initiation: once the crack propagates, the three load curves nearly coincide. The parameters $(k,n;p,q)$ thus govern crack initiation and the fracture process zone, whereas $G$ governs crack propagation.

If $\ell_f$ and $\ell$ are both halved at fixed $h/\ell_f$, the dissipated energy per unit length remains unchanged ($1.126$ against $1.127\,G$). If $\ell_f$ alone is halved, it decreases to $0.564\,G$, that is, by the factor $2\ell_f/\ell=1/2$. The filter radius can thus be chosen freely, provided that \eqref{eq:cal} is satisfied and that the resulting strength, which scales as $(EG/\ell)^{1/2}$, is not exceeded remote from the crack.

\subsection{Effective toughness and directional bias of the mesh}\label{ex:sec:bias}
The calibration \eqref{eq:cal} refers to a displacement jump across a line. In a finite element mesh the opening is spread over a row of elements of height $h$, and all points closer than $\ell_f$ to this row are damaged. If the crack forms the angle $\theta$ with the rows of an aligned mesh, the opened elements form a staircase whose extent normal to the crack is $h(|\cos\theta|+|\sin\theta|)$, and the energy per unit crack area is approximately
\begin{equation}\label{ex:eq:bias}
\frac{G_h(\theta)}{G}\approx\frac{2\ell_f+h\,(|\cos\theta|+|\sin\theta|)}{\ell}
=1+\frac{h}{2\ell_f}\big(|\cos\theta|+|\sin\theta|\big)\qquad(\ell=2\ell_f).
\end{equation}
For a crack along the mesh this gives $1.25$, $1.125$ and $1.063$ for $\ell_f/h=2$, 4 and 8, against $1.252$, $1.127$ and $1.056$ computed with the Type~II model in Table~\ref{num:tab:mesh}. For the curved cracks considered below the computed values range from $1.13$ to $1.27$ and deviate from the estimate by at most $0.07$.

A mesh-dependent, anisotropic surface energy is also found for finite element approximations of the Mumford--Shah functional \cite{Negri1999}. Equation \eqref{ex:eq:bias} has two implications. The excess in toughness vanishes linearly with $h/\ell_f$ and can be compensated by the choice $\ell=2\ell_f+h$. Moreover, on an aligned mesh $G_h$ exhibits a cusp at $\theta=0$, with a slope of $h/(2\ell_f)$ per radian on either side, whereas the energy release rate varies smoothly with the direction. A crack whose preferred direction deviates by no more than a few degrees from a mesh line is therefore constrained to this line. The filter reduces this effect in proportion to $h/\ell_f$ but does not eliminate it at finite $h$. On a free mesh the cusp is absent; free meshes are therefore preferable for the prediction of crack paths.

\subsection{Notched plate in shear}\label{ex:sec:shear}
The remaining examples of this section are analysed on entire specimens without any a priori prescription of the crack path. The material model is of Type~II with $m=1$, and its energy is split spectrally; in plane stress $\lambda$ is replaced by $2\lambda\mu/(\lambda+2\mu)$. The data are listed in Table~\ref{ex:tab:setup}. Two types of mesh are employed: aligned meshes with two levels of conforming local refinement, and free quadrilateral meshes \cite{Geuzaine2009} without a preferred direction.

\begin{table}[tbp]
\centering\small
\caption{Data of the shear plate and the L-shaped panel. The element size $h$ refers to the refined region.}
\label{ex:tab:setup}
\begin{tabular}{lcc}
\toprule
 & shear plate & L-shaped panel\\
\midrule
in-plane size (mm) & $1\times1$ & $500\times500$, legs 250\\
state, thickness (mm) & plane strain, 1 & plane stress, 100\\
$E$ (GPa), $\nu$ & 210, 0.3 & 25.85, 0.18\\
$G$ (N/mm) & 2.7 & 0.095\\
$\ell_f$, $\ell$ (mm) & 0.01, 0.02 & 5, 10\\
$\ell_f/h$ & 2.7; 4.5 & 3; 4.5; 6\\
elements, two-level refinement & 23\,900 & 16\,392; 20\,164\\
elements, free mesh & 24\,772; 16\,638 & 17\,178; 18\,438; 30\,798\\
\bottomrule
\end{tabular}
\end{table}

The square plate with a horizontal notch is clamped at its lower edge and displaced horizontally by $v$ at its upper edge. The elastic constants and the toughness are those of Miehe et al.\ \cite{Miehe2010b}. Following the reproduction of this test in \cite{Castillon2025}, from which the digitised load--displacement curve is taken, the vertical displacement is also fixed along the lateral edges; the initial stiffness of the curve is reproduced only under this condition. For a comparison under identical conditions, the standard phase-field model with quadratic crack density (AT2), spectral split and $\ell=0.015$~mm was in addition solved on the aligned mesh.

\begin{figure}[tbp]
\centering\includegraphics[width=\linewidth]{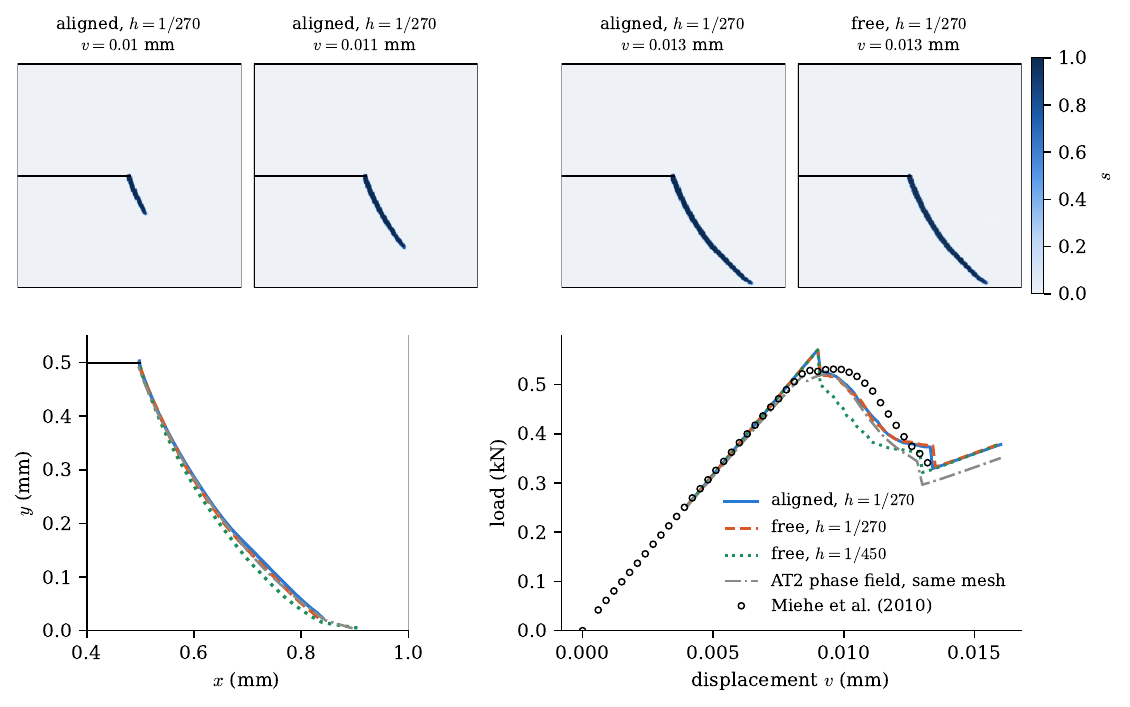}
\caption{Notched plate in shear. Upper row: damage $s$ for three loads on the aligned mesh and for the last load on the free mesh. Lower row: centre lines of the damaged bands and load--displacement curves, with the curve of Miehe et al.\ \cite{Miehe2010b} (digitised data from \cite{Castillon2025}) and an AT2 phase-field solution on the same mesh.}
\label{ex:fig:shear}
\end{figure}

The results are presented in Figure~\ref{ex:fig:shear}. The crack kinks from the notch tip at an angle of about $65^\circ$, curves gradually towards the horizontal and approaches the lower right corner. The peak load is 0.571~kN at $v=9.0\times10^{-3}$~mm on both meshes with $h=1/270$~mm and 0.570~kN on the free mesh with $h=1/450$~mm. It exceeds the values of the phase-field computations, 0.531~kN \cite{Miehe2010b}, 0.522~kN \cite{Castillon2025} and 0.520~kN for our AT2 solution, by 7 to 10\,\%. Differences of this order are to be expected, since the Type~II model remains elastic up to the peak whereas the AT2 model exhibits damage from the beginning of loading; no adjustment of $\ell$ was undertaken. The crack path of the AT2 solution deviates from those of the present model by 0.003~mm on average and by at most 0.009~mm, compared with a filter radius of 0.01~mm. The paths on the two meshes with the same element size differ by 0.0027~mm on average. On the finer mesh the load after the peak is lower by up to 12\,\%, in accordance with the smaller effective toughness \eqref{ex:eq:bias}, and the path deviates by up to 0.019~mm close to the lower edge. The peak load may thus be regarded as converged, whereas the softening branch and the final part of the path retain a dependence on $h$ of this magnitude.

\subsection{L-shaped panel}\label{ex:sec:lpanel}
\begin{figure}[tbp]
\centering\includegraphics[width=\linewidth]{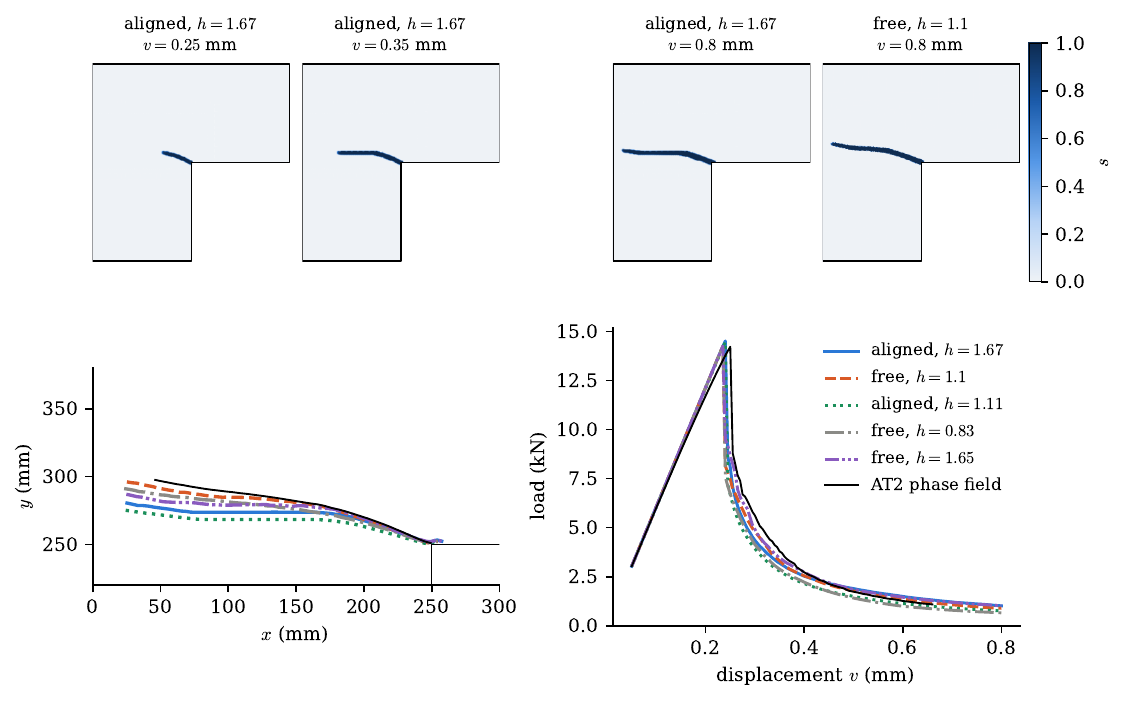}
\caption{L-shaped panel. Upper row: damage $s$ for three loads on an aligned mesh and for the last load on the free mesh with $h=1.1$~mm. Lower row: centre lines of the damaged bands near the corner and load--displacement curves, with an AT2 phase-field solution on the free mesh with $h=1.1$~mm.}
\label{ex:fig:lpanel}
\end{figure}

The geometry and the elastic constants are those of the concrete panels tested by Winkler \cite{Winkler2001}. The lower edge is clamped, and the vertical displacement $v$ is prescribed at a point of the lower face of the horizontal leg, 30~mm from its end; damage is suppressed within 40~mm of this point. A crack nucleates at the re-entrant corner, propagates at about $20^\circ$ to the horizontal and subsequently follows a flatter path (Fig.~\ref{ex:fig:lpanel}), as in the cohesive crack analysis of Unger et al.\ \cite{Unger2007}.

\begin{figure}[tbp]
\centering\includegraphics[width=\linewidth]{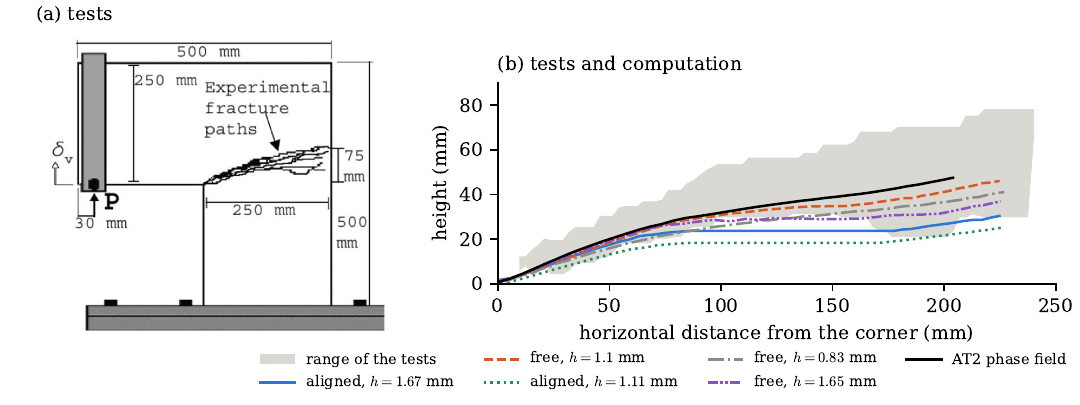}
\caption{L-shaped panel, comparison with the tests of Winkler \cite{Winkler2001}. (a) Observed crack paths, reproduced from \cite{Oliver2004}. (b) Range of the observed paths, digitised from (a), and centre lines of the computed bands; the vertical scale equals the horizontal one.}
\label{ex:fig:lpaneltests}
\end{figure}

Figure~\ref{ex:fig:lpaneltests} compares the computed paths with the cracks observed in the tests, as reproduced by Oliver et al.\ \cite{Oliver2004}. The observed cracks leave the corner at $17^\circ$ to $30^\circ$, measured over the first 60~mm, and spread over a height of about 50~mm at the far side of the panel. On the three free meshes the initial inclination is $17^\circ$ to $21^\circ$, and the computed paths lie within the range of the tests or at most 4~mm below it. On the two aligned meshes the horizontal segments, which follow the mesh lines, carry the crack up to 8 and 13~mm below this range.

The computed peak load of 14.2 to 14.5~kN is twice the measured value of about 7~kN \cite{Coskun2025}. It is confirmed as the response of a brittle panel by four independent results: our AT2 solution on the same mesh (14.2~kN); the elastic stiffness obtained with a separate program (57.4 to 58.7 against 60.7~kN/mm); the load of a sharp crack that propagates under local symmetry, $K_{II}=0$ \cite{Goldstein1974}, which is 13.2~kN at a crack length of 10~mm; and the phase-field computations of Mesgarnejad et al.\ \cite{Mesgarnejad2015}, who report 13.6 to 15.7~kN. The difference from the experiment reflects the quasi-brittle nature of concrete. The measured initial stiffness is lower than that calculated with $E=25.85$~GPa; Coskun et al.\ \cite{Coskun2025} reduce Young's modulus to 18~GPa to match it. Moreover, the fracture process zone of concrete is not small compared with the panel: with a tensile strength of about 2.7~MPa, equation \eqref{eq:strength} would require $\ell\approx EG/\sigma_t^2\approx340$~mm instead of 10~mm. The brittle member adopted here is therefore used to examine the crack path.

Without the filter and with $\ell=h$ the crack follows the mesh lines, horizontally on the aligned mesh and in a zigzag pattern on the free mesh. With the filter the crack is inclined on all meshes, and the peak load is insensitive to the mesh. The crack path is more sensitive. On free meshes its mean distance from the path of a sharp crack with $K_{II}=0$, over $60<x<245$~mm, is 5 to 12~mm for $\ell_f=5$~mm and 1 to 3~mm for $\ell_f=2.5$~mm; it decreases with $\ell_f$ but not with refinement at fixed $\ell_f$. Between free meshes of the same element size the path scatters by about one filter radius, because the energy depends only weakly on the path: for sharp cracks along paths up to 24~mm apart the total energy differs by 2.3\,\%, whereas the effective toughness \eqref{ex:eq:bias} exceeds $G$ by 10 to 20\,\% and varies with the local arrangement of the elements. On the aligned meshes the path contains horizontal segments, and its mean distance from the sharp crack is 11.6 to 16.3~mm.

\subsection{Beams with three holes}\label{ex:sec:threeholes}
Ingraffea and Grigoriu \cite{IngraffeaGrigoriu1990} tested PMMA beams in three-point bending in which an off-centre notch interacts with three holes. The crack path changes qualitatively with small changes of the notch position, which makes these tests a demanding benchmark for path predictions \cite{Bittencourt1996}. The beam is 20~in long and 8~in deep, with supports 1~in from the ends and a central load. The holes, 0.5~in in diameter, lie 4~in from midspan at the heights 2.75, 4.75 and 6.75~in. The notch is located at the distance $e_1$ from midspan and has the depth $e_2$: $(e_1,e_2)=(6,1)$, $(5,1.5)$ and $(4.75,1.5)$~in for beams A, B and C. In the tests the crack entered the middle hole from the side of the notch (A), passed the bottom hole at a distance of about 4~mm and entered the middle hole from the opposite side (B), or entered the bottom hole (C). The data $E=3275$~N/mm$^2$, $\nu=0.35$ and $G=0.315$~N/mm follow \cite{Rahaman2022}. The analysis is in plane stress with $\ell_f=0.6$~mm. An unstructured quadrilateral mesh is refined in two levels to the uniform size $h=\ell_f/4=0.15$~mm in a region that contains the notch tip and all three holes; the meshes consist of 0.58 to 0.86 million elements. All residuals are below $10^{-6}$. The experimental paths were digitised from the reproduction in \cite{Rahaman2022} with an error of about 1~mm, as judged from the positions of the holes.

\begin{figure}[tbp]
\centering\includegraphics[width=\linewidth]{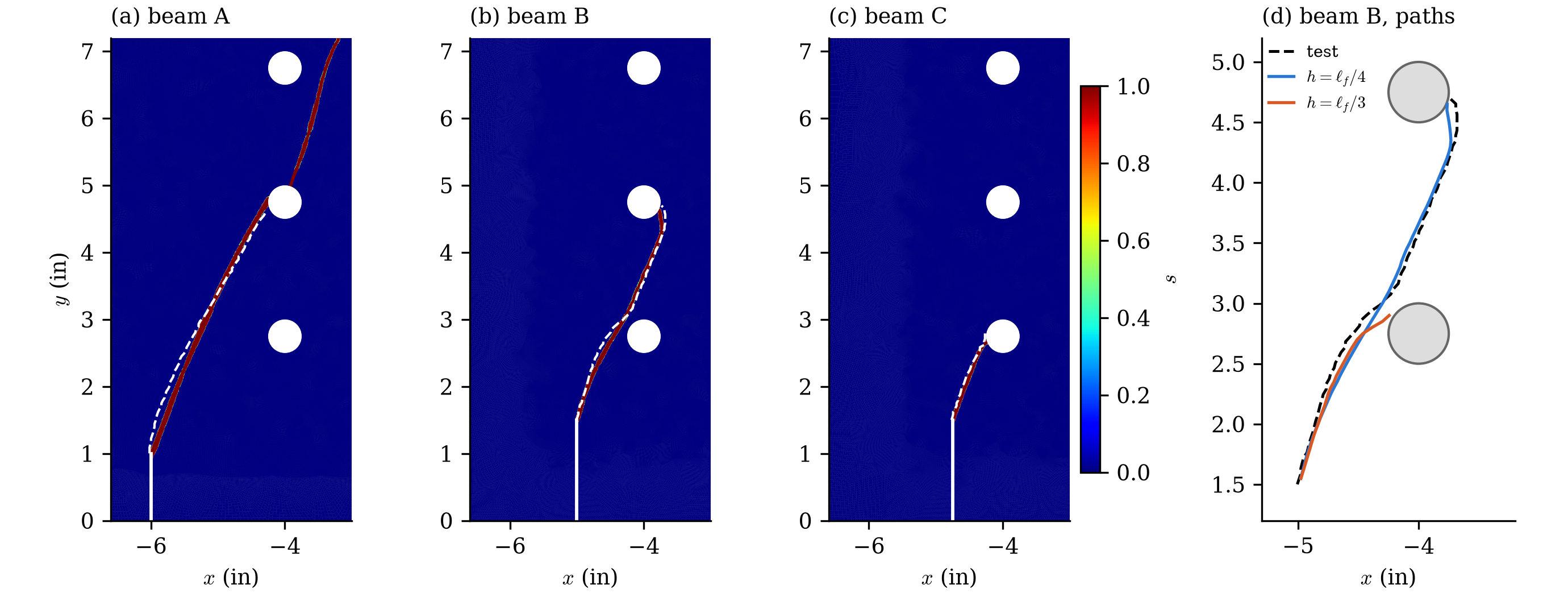}
\caption{Beams with three holes, $\ell_f=0.6$~mm. (a)--(c) Damage for $h=\ell_f/4$ and observed crack paths (dashed) \cite{IngraffeaGrigoriu1990}, digitised from \cite{Rahaman2022}. (d) Beam B: observed path and centre lines of the damaged band for two element sizes. The origin is at midspan on the lower face.}
\label{ex:fig:threeholes}
\end{figure}

\begin{table}[tbp]
\centering\footnotesize
\caption{Beams with three holes: distance of the centre line of the damaged band from the observed crack path, up to the hole that the crack enters; $\ell_f=0.6$~mm.}
\label{ex:tab:threeholes}
\setlength{\tabcolsep}{3.5pt}
\begin{tabular}{lccccc}
\toprule
beam & hole, test & hole, computed & $h/\ell_f$ & mean distance (mm) & largest distance (mm)\\
\midrule
A & middle & middle & 1/4 & 1.8 & 3.5\\
B & middle & middle & 1/4 & 1.0 & 2.3\\
  &        & bottom & 1/3 & 1.1 & 3.2\\
C & bottom & bottom & 1/4 & 0.7 & 1.1\\
\bottomrule
\end{tabular}
\end{table}

\emph{Crack paths.} All three computed cracks enter the same holes as in the tests (Figure~\ref{ex:fig:threeholes}, Table~\ref{ex:tab:threeholes}). The mean distance from the observed paths is 1.8, 1.0 and 0.7~mm for beams A, B and C, which is less than 1\,\% of the beam depth and comparable to the digitisation error. In beam B the crack passes the bottom hole, continues upwards and turns back into the middle hole from the side facing midspan, as observed.

\emph{Mechanism.} The notch lies in a region of combined bending and shear. The crack therefore leaves the notch at an angle and turns towards the section of maximum bending moment, and the holes deflect it only at close range. The beams B and C differ by only 0.25~in in the notch position but belong to different regimes. As the crack approaches the hole, the tensile field between its tip and the free surface pulls it towards the hole, while the bending moment drives it upwards. If the crack arrives close enough, the attraction prevails; otherwise it is merely deflected, passes the hole and resumes its previous direction.

Beam B lies close to the transition between the two regimes and is correspondingly sensitive. With $h=\ell_f/3$ its crack follows nearly the same path up to the level of the bottom hole but then enters it (Figure~\ref{ex:fig:threeholes}d). The directional excess toughness \eqref{ex:eq:bias}, at least 17\,\% for $h=\ell_f/3$ and 12\,\% for $h=\ell_f/4$, is thus sufficient to alter the path in this beam. The passage at this notch position is also obtained in phase-field computations with $\ell=0.254$~mm \cite{Rahaman2022}.

\subsection{Beam with an inclined slit}\label{td:sec:skew}
The formulation is independent of the spatial dimension. As a three-dimensional example, a PMMA beam in three-point bending with a slit inclined at $45^\circ$ through the thickness is considered, which was tested by Lazarus et al.~\cite{Lazarus2008} and computed with a sharp-crack finite element method by Kaczmarczyk et al.~\cite{Kaczmarczyk2017}. The dimensions ($260\times60\times10$\,mm, slit depth $20$\,mm), the constants $E=2800$\,N/mm$^2$, $\nu=0.38$, $G=0.352$\,N/mm and the experimental angle quoted below are taken from \cite{Kaczmarczyk2017}; the length of $120$\,mm given there is interpreted as half the span. Two filter radii are used, $\ell_f=0.93$ and $1.41$\,mm, with $h=\ell_f/2.5$ and $\ell_f/2.25$ near the crack.

\begin{figure}[tbp]
\centering
\begin{minipage}[c]{.69\textwidth}\centering\includegraphics[width=\linewidth]{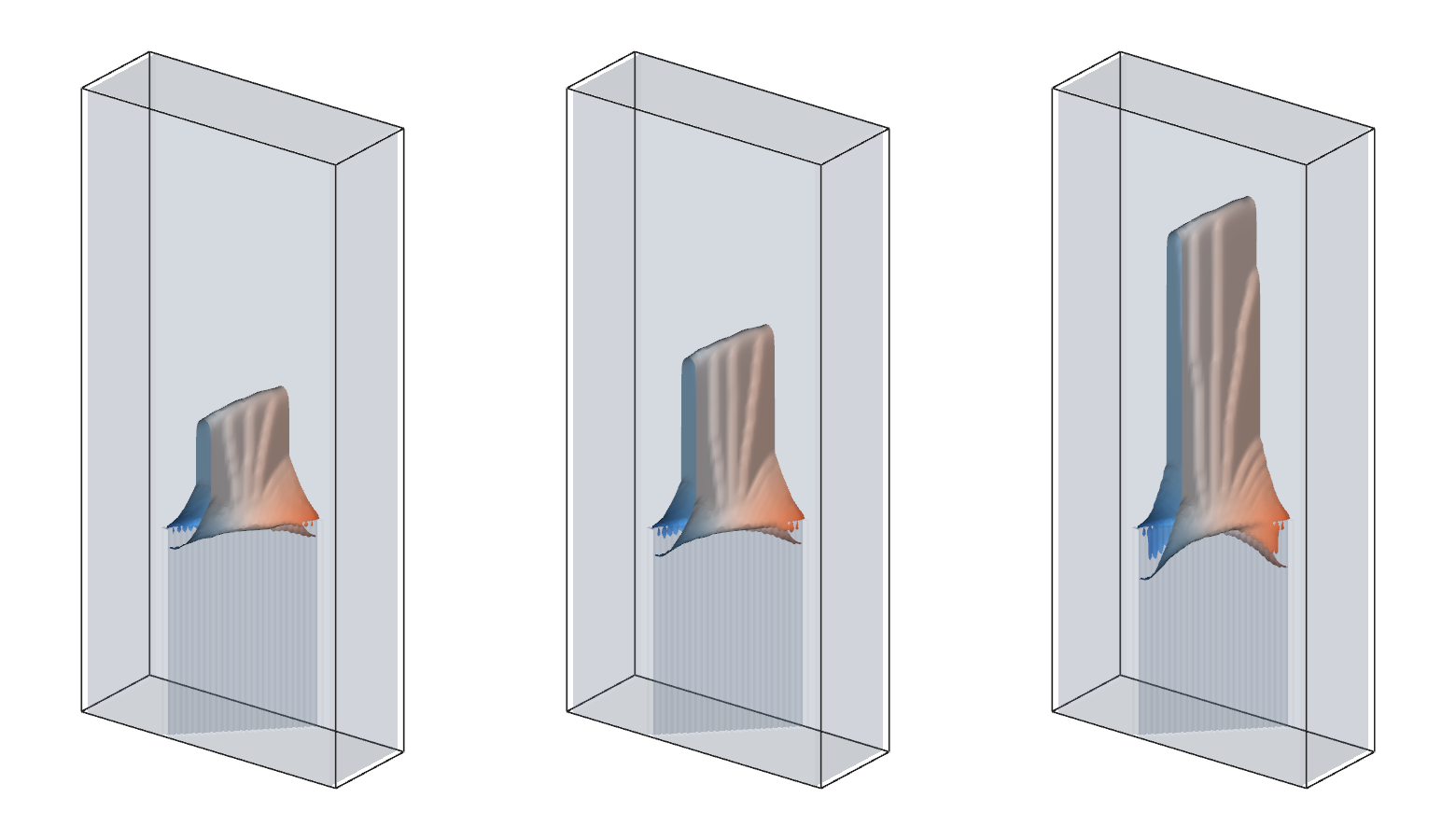}\\(a)\end{minipage}\hfill
\begin{minipage}[c]{.29\textwidth}\centering\includegraphics[width=\linewidth]{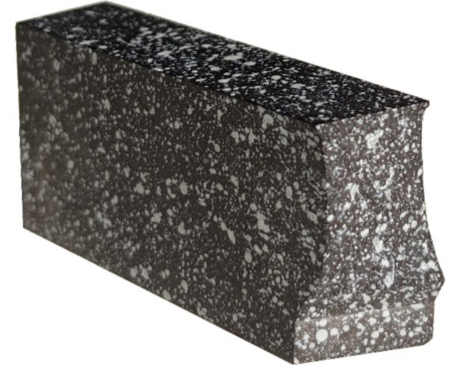}\\[6pt](b)\end{minipage}
\caption{Crack surfaces that start from an inclined notch. (a) Computed beam with a slit at $45^\circ$, central part, $\ell_f=0.93$\,mm: isosurface $s=0.6$ of the damage at $v=0.54$, $0.60$ and $0.90$\,mm (left to right). The colour indicates the position along the beam axis. The width of the damaged zone is about $2\ell_f$. (b) Half of a broken graphite specimen with a V-notch inclined at $30^\circ$ after four-point bending, reproduced from \cite{Hug2020}; the notch is at the bottom.}
\label{td:fig:surface}
\end{figure}

\begin{figure}[tbp]
\centering
\includegraphics[width=\textwidth]{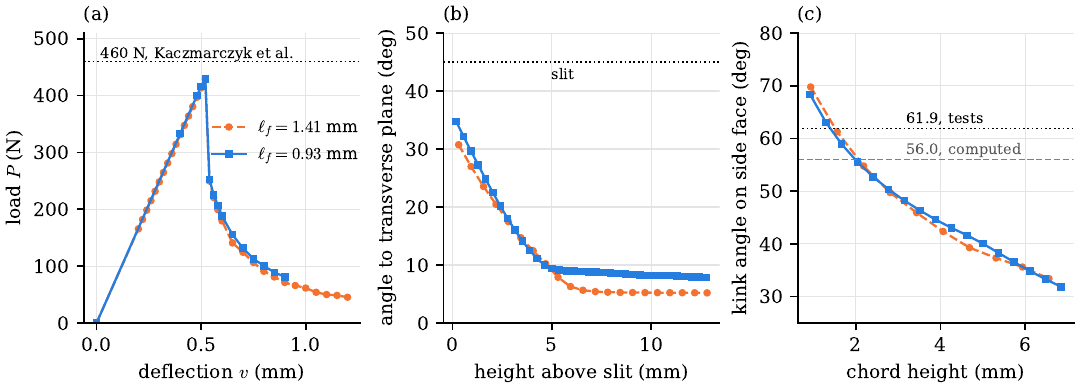}
\caption{Beam with a slit at $45^\circ$. (a) Load versus deflection; the dotted line is the ultimate load computed in \cite{Kaczmarczyk2017}. (b) Angle between the crack front and the transverse plane of the beam versus height above the slit, at $v=0.6$\,mm. (c) Kink angle on the side faces, measured from the end of the slit over a chord of the given height; the lines are the experimental value of \cite{Lazarus2008} as quoted in \cite{Kaczmarczyk2017} and the value computed there.}
\label{td:fig:skew}
\end{figure}

The crack initiates along the slit and rotates about the vertical axis towards the transverse plane, in which it is loaded in pure mode~I (Figure~\ref{td:fig:surface}). The rotation results from energy minimisation alone; no criterion for the propagation direction is used. The same transition from the inclined notch to a transverse crack is seen on the fractured graphite specimen of Hug et al.\ \cite{Hug2020} in Figure~\ref{td:fig:surface}b. Material, notch angle and loading differ from those of the present beam, so that this comparison is qualitative. The angle between the crack front and the transverse plane decreases from $45^\circ$ in the slit to about $10^\circ$ at a height of $5$\,mm and then remains between $5^\circ$ and $9^\circ$; this remainder corresponds to an offset of one or two elements and is attributed to the alignment of the crack with the mesh. The initial kink angle on the side faces was $61.9^\circ$ in the tests and $56.0^\circ$ in the computation of \cite{Kaczmarczyk2017}. In the present model the angle depends on the chord over which it is measured (Figure~\ref{td:fig:skew}c); over chords of $1.3$ to $2.0$\,mm, about one band width, it is $63^\circ$ to $56^\circ$. The measured angle lies within this range. The tests were fatigue tests, so that the load is compared with the computation only: the largest computed load is $429$\,N for both radii, compared with $460$\,N in \cite{Kaczmarczyk2017}. The dissipated energy per unit crack area exceeds $G$ by up to $20\,\%$, as predicted by \eqref{ex:eq:bias} for a filter radius resolved by two to three elements.

\section{Discussion}\label{sec:disc}
\emph{Role of the constitutive functions.} The parameters of the family act at different stages of failure. Quasi-brittle materials with a distinct elastic limit require $\kappa=0$; in this case $k$ determines whether the material hardens after the threshold ($k>1$) or not. The softening tail is governed by $n/\delta$, since $\sigma\propto\varepsilon^{1-2n/\delta}$ for $\delta>0$. Once a crack propagates, only $G$ matters. Provided that a complete softening curve is available, Corollary~\ref{cor:inv} yields the model directly.

\emph{Localisation at the width of the filter.} In the local model a point beyond the stress peak unloads its neighbours, and the damaged zone contracts to a single row of elements, whose dissipated energy vanishes with $h$. With the filter, the energy that drives the damage at a point is an average over a ball of radius $\ell_f$. A narrow zone of large strain therefore damages all points within this distance, and the band width, and with it the energy per unit crack area, is set by the filter and no longer by the mesh.

\emph{Selection of the crack path.} No criterion for the direction is prescribed. Under shear at the tip, the tensile energy is larger on one side, and the crack turns until the field is symmetric again, which corresponds to the condition $K_{II}=0$ for a sharp crack. The kink in the shear test, the deflection towards a hole and the twist of the crack from an inclined slit are manifestations of the same mechanism. Where paths that are far apart release nearly the same energy, small perturbations of the order of the directional excess toughness \eqref{ex:eq:bias} decide between them. Peak loads are insensitive to such perturbations, whereas crack paths are not; the L-shaped panel and beam B in Section~\ref{ex:sec:threeholes} are instances.

\emph{Scope.} The existence and convergence results refer to global minimisers of a single time step with a residual stiffness, and the Griffith limit to models without energy split; their extension to the time-continuous evolution is an open problem. For a prescribed toughness the filter radius determines the strength, so that materials with a large process zone, such as concrete at laboratory scale, call for a member of the family with a long softening tail.

\section{Conclusions}\label{sec:conc}
A unified theory of variational damage models has been presented, in which the field equations follow from a single functional without damage gradient and the damage variable is eliminated at each material point. The principal conclusions are as follows.
\begin{enumerate}
\item The effective energies of all VDMs are exactly the concave functions of stored energy and damage resistance that are homogeneous of degree one and have the correct limits. They are in one-to-one correspondence with probability laws of unit mean. The duality, the bound $\sqrt{2EG/\ell}$ on the tensile strength and the identification from a softening curve follow from this characterisation. Within the four-parameter family, the signs of two exponents determine the type of damage evolution.
\item Filtering of the energy densities inside the functional restores the existence of minimisers and the convergence of finite element minimisers while preserving the variational structure and the pointwise elimination of damage. The calibration $\ell=2\ell_f$ applies uniformly to all models.
\item The computed loads and crack paths agree with phase-field and sharp-crack solutions. In beams with three holes the observed paths are reproduced with mean deviations below 2~mm. The twist of a crack from an inclined slit in three dimensions is obtained without a direction criterion.
\end{enumerate}

\section*{CRediT authorship contribution statement}
\textbf{Huilong Ren:} Conceptualization, Methodology, Software, Validation, Formal analysis, Investigation, Visualization, Writing -- original draft, Writing -- review \& editing.
\textbf{Xiaoying Zhuang:} Supervision, Writing -- review \& editing.
\textbf{Timon Rabczuk:} Supervision, Writing -- review \& editing.

\section*{Declaration of competing interest}
The authors declare that there are no known competing financial interests or personal relationships that could have appeared to influence the work reported in this paper.

\section*{Declaration of generative AI and AI-assisted technologies in the manuscript preparation process}
During the preparation of this work the authors used Claude (Anthropic) to assist with drafting and language editing and with programming, including the scripts for the figures. After using this tool, the authors reviewed and edited the content as needed and take full responsibility for the content of the published article.

\section*{Data availability}
The source code and the data of the numerical examples are available from the corresponding author upon reasonable request.

\section*{Acknowledgements}
The authors gratefully acknowledge the financial support of [funding agency, grant number].

\appendix
\section{Further functions outside the four-parameter family}\label{app:other}
Table~\ref{tab:other} compiles pairs $(g,f)$ that satisfy (H1) and (H2) and are not all contained in the four-parameter family. Each pair corresponds to a unit-mean law by Proposition~\ref{prop:law}.
\begin{table}[h]\centering\small
\caption{Further admissible functions; $s^*$ is given for $\chi>\chic$.}\label{tab:other}
\renewcommand{\arraystretch}{1.45}\setlength{\tabcolsep}{4pt}
\begin{tabular}{>{\raggedright\arraybackslash}p{6.1cm}lll}
\toprule
$g;\ f$ & $r(s)$ & $\chic$ & $s^*(\chi)$\\\midrule
$\cos\frac{\pi s}2;\ s^2$ & $\frac{4s}{\pi\sin(\pi s/2)}$ & $8/\pi^2$ & root; $s=1$ for $\chi\ge4/\pi$\\
$e^s-es;\ s^2$ & $\frac{2s}{e-e^s}$ & $0$ & root\\
$e^s-es;\ s$ & $\frac{1}{e-e^s}$ & $\frac1{e-1}$ & $\ln(e-1/\chi)$\\
$e^s-es;\ e^s-es+2s-1$ & $\frac{2}{e-e^s}-1$ & $\frac{3-e}{e-1}$ & $\ln\big(e-\frac{2}{1+\chi}\big)$\\
$(1-s)^3;\ s^3+3s^2(1-s)+ms(1-s)^2$, $0\le m<3$ & $\frac m3+\big(2-\frac{2m}3\big)\frac{s}{1-s}$ & $\frac m3$ & $\frac{3\chi-m}{3(\chi+2-m)}$\\
$(1-s)^2(1+2s);\ ms^2+(1-m)s^3$, $0\le m<3$ & $\frac{2m+3(1-m)s}{6(1-s)}$ & $\frac m3$ & $\frac{6\chi-2m}{6\chi+3(1-m)}$\\
$(1-s)^2\big[1+(\frac2m-2)s\big];\ s^2[2m-1+2(1-m)s]$, $\frac12\le m\le2$ & $\frac{ms}{1-s}$ & $0$ & $\frac{\chi}{\chi+m}$\\
\bottomrule
\end{tabular}
\end{table}

\section{Proofs}\label{app:proofs}
\begin{proof}[Proof of Proposition~\ref{prop:quad}]
(i) Here $r$ is non-increasing, $e$ is concave, and $e^{**}(D)=D$. The minimum of the affine function $(1-D)\psi+D\Lambda$ is $\min(\psi,\Lambda)$. (ii) The derivative $r=e'$ decreases from $\infty$ to its minimum at $s_0=\kappa/(\kappa-\delta)$ and then increases to $\infty$, so that $e$ is first concave and then convex. The function $e(D)/D$ has the derivative $[De'(D)-e(D)]/D^2$. The numerator has the derivative $De''$; it starts from zero, decreases while $e$ is concave, increases thereafter, and is positive near $D=1$ because $e'(1)=\infty$. It thus has a single zero $D_J$, which lies on the convex branch and is the minimum of $e(D)/D$. The envelope consists of the chord from the origin to $D_J$, with slope $\chi_J=e(D_J)/D_J=e'(D_J)<e(1)/1=1$, and of $e$ itself for $D\ge D_J$. (iii) follows from (ii) by the duality of Section~\ref{sec:dual}.
\end{proof}

\begin{proof}[Proof of Proposition~\ref{prop:peak}]
From $\sigma=gE\varepsilon$ and $\varepsilon\,\dd\chi/\dd\varepsilon=2\chi$, $E_t=E[g+2\chi g'\,\dd s^*/\dd\chi]$, and \eqref{eq:ds} gives \eqref{eq:D}. Let $Z=g-D_s$ and $m=s(1-s)/\Delta$ with $\Delta=\kappa(1-s)+\delta s$. Then $Z=g+2g'm$ and $Z'=g'(1+2m'+2m\,g''/g')$. With $g''/g'=(k-1)/s-(n-1)/(1-s)$ one finds $Z'=g'Q/\Delta^2$, where
\begin{equation}
Q(s)=\Delta^2+2\Delta\,[k-(k+n)s]-2(\delta-\kappa)\,s(1-s)
\end{equation}
is a quadratic polynomial.

\emph{Case $\kappa,\delta>0$.} $Q(0)=\kappa(\kappa+2k)>0$ and $Q(1)=\delta(\delta-2n)<0$, because $\delta<n$. A quadratic polynomial with values of opposite sign at the end points has exactly one root in between. Hence $Z$ first decreases and then increases. Since $Z(0^+)=1$ and $Z(1^-)=0$, it has exactly one zero in $(0,1)$ and changes sign from plus to minus.

\emph{Case $\delta=0$.} Here $n=q$ and $Q=\kappa(1-s)\,l(s)$ with the affine function $l=\kappa(1-s)+2k-2(k+n)s+2s$, $l(0)>0$, $l(1)=2(1-n)$. If $n>1$, the argument is as before. If $n\le1$, $Q>0$, and $Z$ decreases from one to a negative value (or to $-\infty$), again with a single zero.

\emph{Case $\kappa=0$.} Here $k=p$ and $Q=\delta s\,l(s)$ with $l=\delta s+2(k-1)-2(k+n-1)s$, $l(0)=2(k-1)$, $l(1)=\delta-2n<0$. If $k>1$, $Z(0^+)=1$ and $Q$ has one root, so that the first argument applies. If $k\le1$, $Q<0$ on $(0,1)$ and $Z$ increases to $Z(1^-)=0$; it is negative throughout, and the stress decreases as soon as damage starts.

For $\chi\to\infty$ and $\delta>0$, $\sigma\propto\sqrt\chi\,g(s^*)\propto\chi^{1/2-n/\delta}\to0$, because $n>\delta$; for $\delta=0$, $\sigma=0$ for $\chi\ge R$. The area is $W(\infty,\Lambda)=\Lambda$.
\end{proof}

\begin{proof}[Proof of Proposition~\ref{prop:law}]
(a)$\Rightarrow$(b): By Proposition~\ref{prop:env} we may use the convex envelope $e^{**}$. It is continuous with $e^{**}(0)=0$ and $e^{**}(1)=1$, and it is positive on $(0,1]$. Let $V$ be uniformly distributed on $(0,1)$ and $T=(e^{**})'(V)$, which is non-decreasing in $V$ and positive. Then $\mathbb E[T]=\int_0^1(e^{**})'\dd D=1$. Minimising $(1-D)\psi+e^{**}(D)\Lambda=\psi+\int_0^D[\Lambda (e^{**})'-\psi]\dd D'$ means integrating over the set where the integrand is negative, which gives $W=\psi+\mathbb E[\min(0,\Lambda T-\psi)]=\mathbb E[\min(\psi,\Lambda T)]$. Under (H1) and (H2), $V=1-g(S)$ is uniformly distributed and $T=r(S)$; the events $\{T\le\chi\}$ and $\{S\le s^*(\chi)\}$ coincide up to probability zero, which yields \eqref{eq:law}.

(b)$\Rightarrow$(a): Let $Q$ be the quantile function of $T$ and set $g(s)=1-s$, $f(s)=\int_0^sQ(\tau)\dd\tau$. Then $f$ is continuous, convex and positive on $(0,1]$, $f(1)=\mathbb E[T]=1$, and the calculation above gives the energy in (b).

(b)$\Rightarrow$(c): Concavity and homogeneity are preserved by the expectation, and the limits follow from dominated and monotone convergence, the second one because $\Pr(T>0)=1$.

(c)$\Rightarrow$(b): Let $w(\chi)=W(\chi,1)$. By homogeneity $w(\chi)/\chi=W(1,1/\chi)\to1$ for $\chi\to0$, so that $w(0^+)=0$ and $w'(0^+)=1$. A concave function with a finite limit at infinity is non-decreasing. Its right derivative $\bar F=w'$ is therefore non-increasing and right-continuous and decreases from one to zero. It is the survival function of a random variable $T>0$ with $\mathbb E[T]=\int_0^\infty\bar F\dd\chi=w(\infty)-w(0^+)=1$ and $\mathbb E[\min(\chi,T)]=\int_0^\chi\bar F\dd x=w(\chi)$. Uniqueness is clear, since $\bar F$ is the derivative of $w$. Finally, $w$ is $C^1$ if and only if $\bar F$ has no jumps, that is, if $Q$ is strictly increasing and $f$ strictly convex; the last statement then follows from Proposition~\ref{prop:env}.
\end{proof}

\begin{proof}[Proof of Proposition~\ref{prop:bounds}]
(i) Let $\chi=\psi/\Lambda$. For $\chi\le1$, $\min(\chi,1)-\mathbb E\min(\chi,T)=\mathbb E(\chi-T)_+\le\mathbb E(1-T)_+$; for $\chi\ge1$ the difference is $\mathbb E(T-\chi)_+\le\mathbb E(T-1)_+$. Because $\mathbb E[T]=1$, both bounds equal $\tfrac12\mathbb E|T-1|$, and they are attained at $\chi=1$. The last inequality is that of Cauchy and Schwarz. (ii) Since the means are equal, $\mathbb E\min(\chi,T_1)\le\mathbb E\min(\chi,T_2)$ for all $\chi$ is equivalent to $\mathbb E(T_1-\chi)_+\ge\mathbb E(T_2-\chi)_+$ for all $\chi$, which is a well-known characterisation of the convex order. Jensen's inequality shows that $T\equiv1$ is the smallest law and gives the largest energy. (iii) $T$ is not constant and has mean one, so that its essential infimum is smaller and its essential supremum larger than one. (iv) The stress is $\sigma=E\varepsilon\Pr(T>\chi)=\sqrt{2E\Lambda}\,\sqrt\chi\Pr(T>\chi)$. For $\chi\le1$ the product $\sqrt\chi\Pr(T>\chi)$ is at most $\sqrt\chi$, and for $\chi\ge1$ Markov's inequality bounds it by $1/\sqrt\chi$. A value close to one is possible only near $\chi=1$. If the distribution is continuous, the product is a continuous function whose value at $\chi=1$ is $\Pr(T>1)<1$, and the supremum is smaller than one. If $T$ tends to one in probability, $\Pr(T>\chi)\to1$ for every $\chi<1$, and $\varsigma\to1$.
\end{proof}

\begin{proof}[Proof of Proposition~\ref{prop:ell}]
The coefficient of the rank-one term in \eqref{eq:tan} is $-g'/(\Lambda r')=D_s/(2\phi)$, which gives \eqref{eq:acoustic}. A matrix $\bm A_0-c\,\bm v\otimes\bm v$ with positive definite $\bm A_0$ is positive definite if and only if $c\,\bm v\cdot\bm A_0^{-1}\bm v<1$; this is \eqref{eq:ell}. Let $\bm b=\bm A_0^{-1}\bm\tau\bm n$ and $\eps_b=\tfrac12(\bm b\otimes\bm n+\bm n\otimes\bm b)$. Then $X\defeq\bm\tau\bm n\cdot\bm b=\eps:\mathbb C_0:\eps_b\le(2\phi)^{1/2}(\eps_b:\mathbb C_0:\eps_b)^{1/2}=(2\phi)^{1/2}X^{1/2}$ by the Cauchy--Schwarz inequality, hence $X\le2\phi$, with equality if and only if $\eps$ and $\eps_b$ are proportional. If $\eps$ is itself of the form $\eps_b$ with some $\bm b$, then $\bm\tau\bm n=\bm A_0\bm b$ and equality holds.
\end{proof}

\begin{proof}[Proof of Lemma~\ref{lem:scale}]
\emph{Existence and bounds.} Take $\ell_f$ as the unit of length. The scaled domains satisfy an interior cone condition that is uniform for $\ell_f\le\ell_0$, and all constants below depend only on this condition, on $w$ and on $n$. Divide $\Omega$ into cells with volumes $v_a$ and diameters of at most $h$, choose a point $\bm x_a$ in each cell, and let $d_a$ be the solution of the discrete problem. Let $Q$ be a cube of diameter $\tfrac12$ and $m_Q=\sum_{\bm x_a\in Q}v_ad_a$. As $w\ge c_0>0$ for distances up to $\tfrac12$, $1=d_a\sum_bv_bw_{ab}d_b\ge c_0d_am_Q$ for $\bm x_a\in Q$. Multiplication by $v_a$ and summation give $c_0m_Q^2\le\sum_{\bm x_a\in Q}v_a$, which is bounded. The function $p_h(\bm x)=\sum_bv_bw(|\bm x-\bm x_b|)d_b$ involves a bounded number of such cubes, so that $p_h\le C_1$ and $d_a=1/p_h(\bm x_a)\ge1/C_1$. The cone condition then gives $p_h(\bm x)\ge C_1^{-1}\sum_bv_bw(|\bm x-\bm x_b|)\ge c_1>0$ on $\overline\Omega$ for small $h$. Since $w$ is Lipschitz continuous and $\sum_{b}v_bd_b$ over a ball of radius two is bounded, the functions $p_h$ are equicontinuous. By the theorem of Arzel\`a and Ascoli a subsequence converges uniformly to some $p$, and passing to the limit in $p_h(\bm x)=\sum_bv_bw(|\bm x-\bm x_b|)/p_h(\bm x_b)$ gives \eqref{eq:scale} for $d=1/p$, with $1/C_1\le d\le1/c_1$.

\emph{Uniqueness.} Let $e^{z_1}$ and $e^{z_2}$ be two solutions and $\zeta=z_2-z_1$. Both are stationary points of the convex functional $\tfrac12\int\!\!\int w\,e^{z(\bm x)+z(\bm y)}\dd V\dd V-\int z\dd V$, which is therefore constant on the segment between them. Its second derivative, $\tfrac12\int\!\!\int w\,e^{z(\bm x)+z(\bm y)}[\zeta(\bm x)+\zeta(\bm y)]^2\dd V\dd V$, vanishes, so that $\zeta(\bm x)+\zeta(\bm y)=0$ for $|\bm x-\bm y|<1$. With $\bm y\to\bm x$, $\zeta=0$.

\emph{Interior.} The equation and the bounds hold for every solution by uniqueness. If the last statement were false, there would be $\eta>0$, radii $\ell_{f,j}\le\ell_0$ and points $\bm x_j$ whose scaled distances from the boundary tend to infinity, with $|d_j(\bm x_j)-1|>\eta$. After translation of $\bm x_j$ to the origin, equicontinuity yields a locally uniform limit $d$ on $\mathbb R^n$ with $d\,(w*d)=1$, $c\le d\le C$ and $|d(\bm0)-1|\ge\eta$. Let $M=\sup d$. Translating once more along a maximising sequence and passing to the limit we obtain a solution with the same bounds, $d\le M$ and $d(\bm0)=M$. From $w*d\le M$ it follows that $d\ge1/M$, whereas $(w*d)(\bm0)=1/M$. Because $w$ is a positive weight of unit integral on the unit ball, $d=1/M$ there, in particular $M=d(\bm0)=1/M$. Hence $M=1$. The original limit then satisfies $1=1/M\le d\le M=1$, which contradicts $|d(\bm0)-1|\ge\eta$. The constants $c$ and $C$ may be replaced by $\min(c,1)$ and $\max(C,1)$.
\end{proof}

\begin{proof}[Proof of Corollary~\ref{cor:griffith}]
\emph{Convolution.} The proof rests on \cite[Theorem~2.1 and Corollary~2.3]{Marziani2023}, where every function is extended to a fixed neighbourhood of the domain and the limit does not depend on the extension. We denote by $F_\ell^{\mathrm e}(\cdot,A)$ the functional of that theorem on a Lipschitz domain $A$. Its limit for $A=\Omega$ is $\alpha\int_\Omega\hat\phi\dd V+\beta\int_{J_{\bm u}}\varphi(\bm\nu)\dd\mathcal H^{n-1}$ with $\varphi(\bm\nu)=2\sup_{\bm y}|\bm y\cdot\bm\nu|$, where $\bm y$ ranges over the support of the kernel scaled to unit radius. The density $\hat\phi$ is given by the minimum of $\int\phi$ over a cube under affine boundary values, divided by the volume. Since $\phi$ is convex and does not depend on $\ell_f$, Jensen's inequality shows that the affine function is a minimiser, and $\hat\phi=\phi$. The density is thus the same for all subsequences, and the whole sequence converges. For the unit ball $\varphi=2$, and $2\beta=G$. 

Let $F_\ell$ be the filtered energy with the convolution in which $\phi$ is set to zero outside $\Omega$. Since $\omega$ is non-decreasing, $F_\ell\le F_\ell^{\mathrm e}(\cdot,\Omega)$, and a recovery sequence of the theorem gives the upper bound for $F_\ell$. For the lower bound let $A$ be a Lipschitz domain with $\overline A\subset\Omega$. If $\ell_f$ is smaller than the distance of $A$ from $\partial\Omega$, the convolution at the points of $A$ involves only values in $\Omega$. The restriction of the outer integral in $F_\ell$ to $A$ is then $F_\ell^{\mathrm e}(\cdot,A)$, with the function itself as its extension, and the theorem on $A$ bounds the lower limit of $F_\ell$ from below by the energy \eqref{eq:griffith} of $A$. With $A\uparrow\Omega$ the result follows for the convolution.

\emph{Symmetric scaling.} Let $F_\ell^{\mathrm s}$ be the filtered energy with the symmetric scaling, and $F$ the limit \eqref{eq:griffith}, and let a second argument $A$ denote the restriction of the outer integral, or of $F$, to $A\subset\Omega$. By Proposition~\ref{prop:one} and \eqref{eq:BDM}, $\omega$ is non-decreasing and concave with $\omega(0)=0$, so that $\omega(\lambda t)\ge\lambda\,\omega(t)$ for $\lambda\le1$ and $\omega(\lambda t)\le\lambda\,\omega(t)$ for $\lambda\ge1$. Let $A$ be a Lipschitz domain with $\overline A\subset\Omega$, and let $0<\eta<1$. By Lemma~\ref{lem:scale}, for small $\ell_f$ the scaled kernel lies between $(1-\eta)^2w$ and $(1+\eta)^2w$ if $\bm x\in A$, and it is nowhere larger than $C^2w$.

\emph{Lower bound.} Let $\bm u_\ell\to\bm u$ in measure. Then $F_\ell^{\mathrm s}(\bm u_\ell)\ge(1-\eta)^2F_\ell(\bm u_\ell,A)$. As shown above, $F_\ell(\cdot,A)$ is for small $\ell_f$ the functional of \cite[Theorem~2.1]{Marziani2023} on $A$, with $\bm u_\ell$ itself as the extension. The theorem gives $\liminf F_\ell^{\mathrm s}(\bm u_\ell)\ge(1-\eta)^2F(\bm u,A)$. The bound is uniform in $A$. If the left-hand side is finite, $\bm u\in GSBD^2(\Omega)$, and $\eta\to0$ and $A\uparrow\Omega$ give the lower bound.

\emph{Upper bound.} Let $F(\bm u)<\infty$ and let $\bm u_\ell$ be a recovery sequence for $F_\ell$. Then
\begin{equation}
F_\ell^{\mathrm s}(\bm u_\ell)\le(1+\eta)^2F_\ell(\bm u_\ell,A)+C^2\,F_\ell(\bm u_\ell,\Omega\setminus A)\le(1+\eta)^2F_\ell(\bm u_\ell)+C^2\big[F_\ell(\bm u_\ell)-F_\ell(\bm u_\ell,A)\big].
\end{equation}
The upper limit of the right-hand side is at most $(1+\eta)^2F(\bm u)+C^2[F(\bm u)-F(\bm u,A)]$, where the lower bound on $A$ has been used. With $\eta\to0$ and $A\uparrow\Omega$ the last term vanishes.
\end{proof}

\begin{proof}[Proof of Proposition~\ref{prop:exist}]
(i) By $\phi^++\phi^-=\tfrac\lambda2(\operatorname{tr}\eps)^2+\mu\,\eps:\eps$ and Korn's inequality, $J$ is coercive on the admissible set. Let $\bm u_m$ be a minimising sequence; a subsequence converges weakly to $\bm u$ in $H^1$. For fixed $\bm x$ the functional $\eps\mapsto\int_\Omega\overline w(\bm x,\bm y)\psi_i(\eps(\bm y))\dd V_{\bm y}$ is convex and continuous on $L^2(\Omega)$, because $\overline w\ge0$ is bounded, and therefore weakly lower semicontinuous. Hence
\begin{equation}\label{eq:lsc}
\liminf_{m\to\infty}\big(\Filt\psi_i(\eps_m)\big)(\bm x)\ge\big(\Filt\psi_i(\eps)\big)(\bm x)\qquad\text{for every }\bm x\in\Omega .
\end{equation}
Since $\overline W$ is continuous and non-decreasing, Fatou's lemma gives
\begin{equation}
\liminf_{m\to\infty}\int_\Omega\overline W\big(\bm x,\Filt\psi_1(\eps_m),\dots\big)\dd V\ge\int_\Omega\overline W\big(\bm x,\Filt\psi_1(\eps),\dots\big)\dd V .
\end{equation}
The remaining terms are convex or linear. Thus $J(\bm u)\le\liminf_mJ(\bm u_m)$.

(ii) If $\bm v_h\to\bm v$ strongly in $H^1$, then $\psi_i(\eps(\bm v_h))\to\psi_i(\eps(\bm v))$ in $L^1$, their images under $\Filt$ converge uniformly, and $J(\bm v_h)\to J(\bm v)$. Approximating a minimiser $\bm u^*$ by $\bm v_h\in V_h$ gives $\limsup J(\bm u_h)\le J(\bm u^*)$. By (i), weak limits $\bm u$ of $\bm u_h$ satisfy $J(\bm u)\le\liminf J(\bm u_h)$, so that they are minimisers and the energies converge. Since each term of $J$ is lower semicontinuous and their sum converges, each term converges separately. In particular $\int(\phi^++\phi^-)\dd V$ converges, which is the square of a norm of $\eps$, and weak convergence together with convergence of the norm is strong convergence. Then $\psi_i(\eps_h)$ converges in $L^1$, and $\Filt\psi_i(\eps_h)$ converges uniformly and is uniformly bounded. For the single-phase model, $s^*$ is continuous under (H1) and (H2) and monotone with a limit at infinity, hence uniformly continuous on $[0,\infty)$, and $s=\max\{s^{(j)},s^*(\Filt\phi^+/a)\}$ converges uniformly.
\end{proof}

\begin{proof}[Proof of Proposition~\ref{prop:crack}]
Let $u'=U/h$ on an interval of length $h$ and $u'=0$ elsewhere. Then $\overline\psi_1$ vanishes at distances larger than $\ell_f$ from the interval. For $h\to0$, $\int\psi_1\dd x=EU^2/(2h)\to\infty$, and $\overline\psi_1\to\infty$ and $W\to a$ at all points closer than $\ell_f$. The energy therefore tends to $a$ times the length of the part of the bar within the distance $\ell_f$. This length is $\ell_f$ if the interval lies at an end, which proves the upper bound, and $2\ell_f$ if its distance from both ends is at least $\ell_f$.

For the lower bound let $\ell'<\ell_f$ and divide the bar into $m$ equal intervals of length $\tau\le\ell'$. On at least one of them, $I=(\alpha,\beta)$, the integral of $\langle u'\rangle_+$ is not smaller than $U/m$, and by the Cauchy--Schwarz inequality the integral of $\psi_1$ over $I$ is at least $EU^2/(2m^2\tau)$. All points of $I$ are closer than $\ell'$ to every point $x$ with $\beta-\ell'\le x\le\alpha+\ell'$. As $L\ge2\ell_f$, at least one of the intervals $(\alpha,\alpha+\ell')$ and $(\beta-\ell',\beta)$ lies in the bar and consists of such points. On it $\overline\psi_1\ge c\,U^2$ with $c>0$ independent of $u$ and $U$. The energy is at least $\ell'\,W(cU^2,a)$, which tends to $\ell'a$ for $U\to\infty$. Since $\ell'<\ell_f$ is arbitrary, the assertion follows.
\end{proof}

\bibliographystyle{elsarticle-num}
\bibliography{refs}
\end{document}